\documentclass[aps,reprint,twocolumn,longbibliography]{revtex4-2}

\usepackage{amsmath}
\usepackage{amssymb}
\usepackage{bm}
\usepackage{graphicx}

\usepackage[
    colorlinks=true,
    linkcolor=blue,
    citecolor=blue,
    urlcolor=blue
]{hyperref}
\usepackage{xcolor}

\begin{document}

\title{Kovacs memory in generalized Langevin dynamics: Signatures and timescales}

\author{André Degro}
\author{Joachim Dzubiella}
\affiliation{Applied Theoretical Physics-Computational Physics, Institute of Physics, University of Freiburg, 79104 Freiburg, Germany}

\date{\today}
\begin{abstract}
The Kovacs effect is a memory phenomenon observed across
diverse physical systems and scales, offering a simple
protocol to probe hidden dynamics. We examine a minimal
generalized Langevin equation (GLE) description connecting
memory kernels to measurable Kovacs signatures.
For an overdamped harmonic model with instantaneous friction,
we identify a broad class of memory kernels, including
positive sums of decaying exponentials, that produces
a normal Kovacs response with a single maximum.
Even a single exponential memory term generates normal, anomalous,
and damped oscillatory responses as its amplitude varies
within the stable regime. By comparing with a finite-mass
harmonic oscillator, we clarify how unobserved velocity
produces memory and how the responses distinguish inertial persistence
from the directly driven overdamped GLE.
For positive multiexponential kernels, we prove that the peak delay is independent of our driving protocol if and only if the kernel contains a single distinct memory time. Moreover, we demonstrate that the hump height is nonmonotonic in the memory strength and derive asymptotic scaling laws for its optimum. Finally, fits to published nanoparticle and colloidal
relaxation data illustrate the extraction of effective
memory times and prediction of other Kovacs protocols
without refitting.
Our framework provides a simple quantitative basis for interpreting
Kovacs responses and inferring hidden dynamics within
a specified model.
\end{abstract}
\maketitle

\section{Introduction}
\label{sec:intro}
\begin{figure}[htb]
	\centering
	\includegraphics[width=\linewidth]{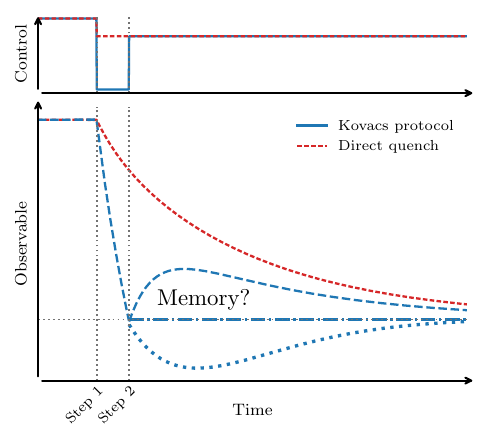}
	\caption{Illustration of the Kovacs protocol. The upper panel shows the external control parameter; the lower panel shows the corresponding observable. For a direct quench at step 1, the observable relaxes monotonically toward its equilibrium value (red dashed line). In the Kovacs protocol, the control is switched in a second step, when the observable value coincides with its final equilibrium value. In the absence of hidden memory, the observable would remain at equilibrium after the switch (blue dash-dotted line). Memory instead leads to a subsequent deviation, producing either a maximum (normal Kovacs effect, blue dashed line) or a minimum (anomalous Kovacs effect, blue dotted line) before the system returns to equilibrium. Thus, although the observable has reached its equilibrium value in step 2, the system retains information about its previous history.
}\label{fig:Kovacs_sketch}
\end{figure}

A system can attain the equilibrium value of an observable
without having reached equilibrium. The Kovacs effect
demonstrates this through a simple two-step protocol.
In the classical experiment, a polymer initially in equilibrium at a
high temperature is cooled to a low temperature, and held there, until its volume matches the
equilibrium volume at an intermediate final temperature.
When the temperature is raised to this value, the volume
does not remain constant: it passes through a maximum
before returning to equilibrium~\cite{Kovacs,Kovacs1979}.
This Kovacs hump reveals information about the preparation
history that is not captured by the instantaneous volume, 
see Fig.~\ref{fig:Kovacs_sketch}.

Historically associated with glassy relaxation and complex
energy landscapes~\cite{Bertin2003}, the effect is now known
across diverse systems and scales, see, for example, a recent review~\cite{Teza2026}. Examples include
active-particle systems~\cite{Kuersten2017}, granular gases
and fluids~\cite{Patron2023,Prados2014,VegaReyes2025},
and colloidal systems~\cite{Groh2025,MiguelIbanez2026}. It occurs both
far outside linear response~\cite{Kuersten2017} and in
minimal models such as a three-state
system~\cite{Peyrard2020}. Neither glassy dynamics nor
a broad range of relaxation times is therefore required.

The Kovacs protocol tests preparation dependence:
two preparations with the same instantaneous mean
observable can yield different subsequent mean responses
under identical forcing. We refer to this failure of
the mean observable to specify its own future evolution
as process memory, or simply memory~
\cite{LapollaGodec2019,MemoryHysteresis}.
Unobserved variables or correlations retain information
about the preparation and feed back into the observed
dynamics. But what are the minimal ingredients in a model for a detectable Kovacs memory effect and how do they classify Kovacs signatures?

Beyond detecting memory, we consider how the details of the Kovacs hump's signature, that is, its sign, height, timing, and width change with past forcing and with hidden underlying memory parameters. Here, the distinction between normal and anomalous responses is particularly informative. For a cooling-like protocol with downward relaxation,
the normal hump is a maximum above the final equilibrium
value, see Fig.~\ref{fig:Kovacs_sketch}. An anomalous response instead develops a minimum,
as found in granular and optically trapped
systems~\cite{Prados2014,SanchezRey2021,VegaReyes2025,Militaru2021}.
The signs reverse for a heating-like protocol with upward relaxation after the first step.
Responses with several extrema have also been
reported~\cite{Lasanta2019}, while related oscillatory
relaxation occurs in driven viscoelastic and active
environments~\cite{Berner2018,Shea2024}.
Even a finite-mass harmonic oscillator in the overdamped regime can
exhibit an anomalous minimum under the cooling-like protocol. At the second switch, the
oscillator reaches its final equilibrium position with a negative
velocity. It therefore moves below that position before returning
to equilibrium. Here the velocity at the switch carries information
about the preparation that the position alone cannot reveal.

Several theoretical approaches have addressed Kovacs behavior~\cite{Kovacs1979,Prados2010,Bouchbinder2010,Diezemann2011,Godreche2022}.
Particularly relevant is the master-equation analysis of Prados and Brey~\cite{Prados2010}, which expresses the Kovacs response in terms of the direct relaxation function within linear response. For a positive relaxation spectrum containing more than one distinct rate, they established a normal hump with a unique maximum, bounded by the normalized direct relaxation. They also characterized its protocol dependence and demonstrated a protocol-independent normalized shape in a two-rate example. This framework has been applied to other systems~\cite{Kuersten2017,RuizGarcia2014}, extended to athermal stationary states~\cite{Plata2017}, and used to explain anomalous Kovacs responses within linear response through a negative relaxation-mode weight~\cite{SanchezRey2021}.

Generalized Langevin equations (GLEs) offer a complementary description in which eliminated degrees of freedom enter through a memory kernel. Nonequilibrium self-consistent GLE theory has been used to describe Kovacs signatures in glass-forming systems~\cite{LiraEscobedo2021}. A minimal micromechanical model with a GLE representation also describes nonmonotonic colloidal recoil in a viscoelastic fluid~\cite{Vaidya2025}, although its driving-and-release protocol differs from the force-matching protocol considered here. These studies motivate a systematic connection between memory kernel structure and Kovacs response: which kernel properties determine the sign and shape of the response, and what can its protocol dependence reveal about the kernel?

In this work, we address these questions within a minimal linear, overdamped GLE. We show that complete monotonicity of the memory kernel guarantees the positive relaxation spectrum underlying the normal-hump result of Prados and Brey. We also obtain a converse to the protocol independence of the hump shape found in their two-rate example: within the GLE considered here, for memory kernels that are finite sums of exponentials with positive amplitudes, exact protocol independence of the peak delay requires a single distinct kernel relaxation time. Furthermore, for a single exponential memory term, we classify normal, anomalous, and oscillatory responses in terms of the kernel parameters. Comparison with an inertial oscillator further shows how identical decay rates can yield different responses to force switches because of differences in how the force enters the dynamics. Moreover, we relate hump characteristics to the past input and the underlying memory strength and timescale. Finally, we derive relations between observable relaxation rates and explore the extraction of effective memory parameters from literature data.

Section~\ref{sec:formalism} introduces the model,
Sec.~\ref{sec:general_kernels} establishes conditions for
a normal hump, and Sec.~\ref{sec:multiexp} examines
exponential kernels and inertia.
Sections~\ref{sec:characterizing_the_hump}
and~\ref{sec:fitting} address hump characterization
and inference from published data, respectively.

\section{GLE formalism}
\label{sec:formalism}
We consider an observable $x(t)$ governed by a generalized Langevin equation (GLE) for a harmonically
confined degree of freedom subject to a time-dependent external control force $f(t)$,
\begin{equation}
    m\ddot{x}(t)
    = -kx(t)
    - \int_0^t \Gamma(t-t')\dot{x}(t')\,dt'
    + f(t) + \xi(t).
    \label{eq:gle_general}
\end{equation}
Here, $m>0$ is the mass, $k>0$ is the spring constant, $\Gamma(t)$
is the friction kernel, and $\xi(t)$ is a random force.
The convolution accounts for the dependence of the friction force
on the past motion. Equations of this form are widely used to
describe dynamics with
memory~\cite{Kiefer2025,Daldrop2018,Mitterwallner2020,Mitterwallner2020a}. GLEs can be derived from microscopic dynamics using
projection-operator methods; see Ref.~\cite{Schilling2022}
for a review and Refs.~\cite{Netz2024,Hery2024,Widder,Koch2026,Mehrotra2026}
for recent developments. A physical example is a harmonically
trapped particle in a viscoelastic medium, whose delayed response
gives rise to friction with
memory~\cite{KrishnaKumar2023,GomezSolano2015,Berner2018}.

Here, we focus on the ensemble-averaged response to a prescribed
force protocol. Assuming a zero-mean random force,
$\langle\xi(t)\rangle=0$, averaging the linear GLE yields
a closed deterministic equation for the mean position.
In the following, $x(t)$, for simplicity, denotes this ensemble mean.
The noise correlations do not enter this mean-response equation,
and we therefore do not need to specify a fluctuation--dissipation
relation. Accordingly, the stationary reference states considered below do not need not be thermodynamic equilibrium states.

To allow an immediate reversal of the mean motion at the
matching switch while keeping the position continuous,
we neglect inertia and retain instantaneous friction.
We write $\Gamma(t)=\gamma\delta(t)+K(t)$, with $\gamma>0$
and a regular memory kernel $K(t)$, interpreting the $\delta$-term in the causal convention so that it contributes the instantaneous friction
$-\gamma\dot{x}(t)$. An ideal force step then produces the velocity jump
$\gamma\Delta\dot{x}=\Delta f$; without instantaneous
friction, the massless model would instead exhibit position
jumps; see Appendix~\ref{sec:discussion_instant_damping}.
The resulting equation for the mean position is
\begin{equation}
	\gamma\dot{x}(t) = -kx(t) - \int_{0}^{t} K(t-t') \dot{x}(t') dt' + f(t).
	\label{eq:gle} 
\end{equation}

For the Kovacs driving protocol we assume for simplicity that the external force in the final state vanishes. Nonzero final forces can due to linearity be removed by shifting the equilibrium displacement and force. The system is initially prepared in the stationary state corresponding to the constant force \(f_1>0\), with mean position \(x(0)=f_1/k\) and vanishing mean memory force. At \(t=0\), the force is switched to \(-f_2<f_1\) (Step 1 in Fig.~\ref{fig:Kovacs_sketch}) and held there until \(t=t_w\)  (Step 2 in Fig.~\ref{fig:Kovacs_sketch}). From now on we assume $f_1, f_2 >0$, such that the force jumps are given by $\Delta f_1 = - (f_1+f_2)$ for Kovacs jump one and $\Delta f_2 =f_2$ for Kovacs jump two.
The Kovacs protocol is thus given by
\begin{equation}
f(t) = \begin{cases}
f_1, & t < 0,\\
-f_2, & 0 \le t < t_w,\\
0, & t \ge t_w.
\end{cases}
\label{eq:kovacs_force_profile}
\end{equation}
The model parameters remain fixed across both switches; only the control force changes. The Kovacs waiting time $t_w$ is defined as the first time at which
the mean position, evolving under the intermediate force $-f_2$,
reaches the stationary state position corresponding to the final
force $f=0$, i.e., $x(t_w)=0$. It is determined by the system's dynamics and the external forces and is thus not a free parameter. 

By including the external force in the potential one easily sees that our model could be experimentally realized with an optically trapped colloid in a viscoelastic fluid where the trap center is shifted instantaneously at the switching times. Note that this differs from the protocol used by Vaidya {\it et al.}~\cite{Vaidya2025} There the trap was moved first with an initial constant positive velocity, then with a constant negative velocity until it was turned off at the waiting time.

\section{Memory-kernel criterion for a normal Kovacs hump}
\label{sec:general_kernels}

The linear-response analysis of Prados and Brey establishes
that a positive relaxation spectrum with more than one
contributing rate produces a normal Kovacs hump with a unique
maximum~\cite{Prados2010}.
Here, we identify a sufficient condition directly on the
memory kernel of Eq.~\eqref{eq:gle} that ensures this spectral
property. 
To derive this kernel criterion from the
established spectral result, we also first express the response
to the force protocol in terms of the normalized direct
relaxation function. Parts of the analytical development used AI assistance,
as detailed in the AI Use Disclosure.

For fixed $k$, $\gamma$, and $K$, the mean dynamics is linear
and invariant under time translations. Its causal response
function is defined, for vanishing initial conditions, by
\begin{equation}
    \chi(s)=\frac{x(s)}{f(s)}
    =\frac{1}{k+\gamma s+sK(s)},
\end{equation}
with the Laplace transform
\begin{equation}
    g(s):=\mathcal{L}[g](s)
    =\int_0^\infty g(t)e^{-st}\,dt.
\end{equation}
For stable relaxation with static susceptibility $1/k$,
we define
\begin{equation}
    \phi_x(t)=k\int_{-\infty}^{0}\chi(t-t')\,d t'.
    \label{eq:direct_relaxation_general}
\end{equation}
Thus, $\phi_x(t)$ describes the normalized relaxation from $1$ to $0$ after
switching off a constant force from its stationary state.
Now consider the Kovacs protocol~(\ref{eq:kovacs_force_profile}). Linear superposition gives
\begin{equation}
    x(t)=\frac{f_1+f_2}{k}\phi_x(t)-\frac{f_2}{k},
    \qquad 0\leq t\leq t_w.
\end{equation}
The matching condition $x(t_w)=0$ therefore implies
\begin{equation}
    \phi_x(t_w)=\frac{f_2}{f_1+f_2}\in(0,1).
    \label{eq:kovacs_matching_general}
\end{equation}
After the second switch,
\begin{equation}
    x(t)=\frac{f_1+f_2}{k}\phi_x(t)
         -\frac{f_2}{k}\phi_x(t-t_w),
    \qquad t\geq t_w.
\end{equation}
Consequently, the normalized Kovacs response is
\begin{align}
    K^*(t)&:=\frac{kx(t)}{f_1} \nonumber \\
    &=    \frac{\phi_x(t)-\phi_x(t_w)\phi_x(t-t_w)}{1-\phi_x(t_w)},    \qquad t\geq t_w. \label{eq:kovacs_superposition_general}
\end{align}
This is the same superposition form as in the master-equation treatment~\cite{Prados2010}.
For the present linear GLE with fixed parameters, it is exact
and does not require small force jumps. Its derivation also
does not require a positive relaxation spectrum: it remains
valid for stable anomalous and oscillatory responses whenever
the matching condition is satisfied. Additional properties of
$\phi_x$ are needed to guarantee a normal hump.

We now impose a sufficient condition on the memory kernel
that supplies these properties. Specifically, let
$K\not\equiv0$ be completely monotone,
\begin{equation}
    (-1)^n\frac{d^nK(t)}{dt^n}\geq0,
    \qquad t>0,\quad n=0,1,2,\ldots,
\end{equation}
continuous on $[0,\infty)$, and decaying to zero as
$t\to\infty$. Complete monotonicity includes infinite
differentiability on $(0,\infty)$. The decay assumption ensures relaxation to a stationary state
$x_{\mathrm{s}}=f/k$ under a constant force.
Examples include exponential decays, stretched exponentials
$e^{-(t/\tau)^\beta}$ with $\tau>0$ and $0<\beta\leq1$,
shifted power laws $(t+a)^{-\alpha}$ with $a,\alpha>0$,
and positive discrete or continuous linear combinations of these functions.

For $k>0$ and $\gamma>0$, these assumptions imply that the
response function has the positive spectral representation
\begin{equation}
    \chi(t)=\int_0^\infty
    \rho(\lambda)e^{-\lambda t}\,d\lambda,
    \qquad \rho(\lambda)\geq0.
    \label{eq:general_response}
\end{equation}
A proof is given in Appendix~\ref{sec:bernstein_stuff}.
The spectral distribution may contain $\delta$-peaks.
Equation~\eqref{eq:direct_relaxation_general} then yields
\begin{equation}
    \phi_x(t)
    = k\int_0^\infty
      \frac{\rho(\lambda)}{\lambda}\,e^{-\lambda t}\,d\lambda,
    \qquad t\geq 0.
    \label{eq:positive_relaxation_spectrum}
\end{equation}
Here the contributing rates are all positive and the spectrum has
no mass at $\lambda=0$.
Thus, complete monotonicity of the memory kernel implies
the positive relaxation spectrum required for the
Prados--Brey normal-hump result.

The positive relaxation spectrum further ensures that
$x(t)>0$ for all $t>t_w$ and that the response has exactly
one maximum before returning to zero. A derivation following~\cite{Prados2010} in the present notation is included in
Appendix~\ref{sec:Prados_relation}.
The nontrivial decaying kernels considered here exclude
the single-rate case, for which the Kovacs response
vanishes.

Thus, we have demonstrated a sufficient criterion for the memory: every nontrivial completely monotone kernel
satisfying the stated regularity and decay assumptions
produces a normal Kovacs hump with a unique maximum.
Complete monotonicity is not asserted to be necessary.
The superposition identity Eq.~\eqref{eq:kovacs_superposition_general} applies more
generally; the kernel criterion guarantees the spectral
property that fixes the response to be normal.

\begin{figure*}[htb]
	\centering
	\includegraphics[width=\linewidth]{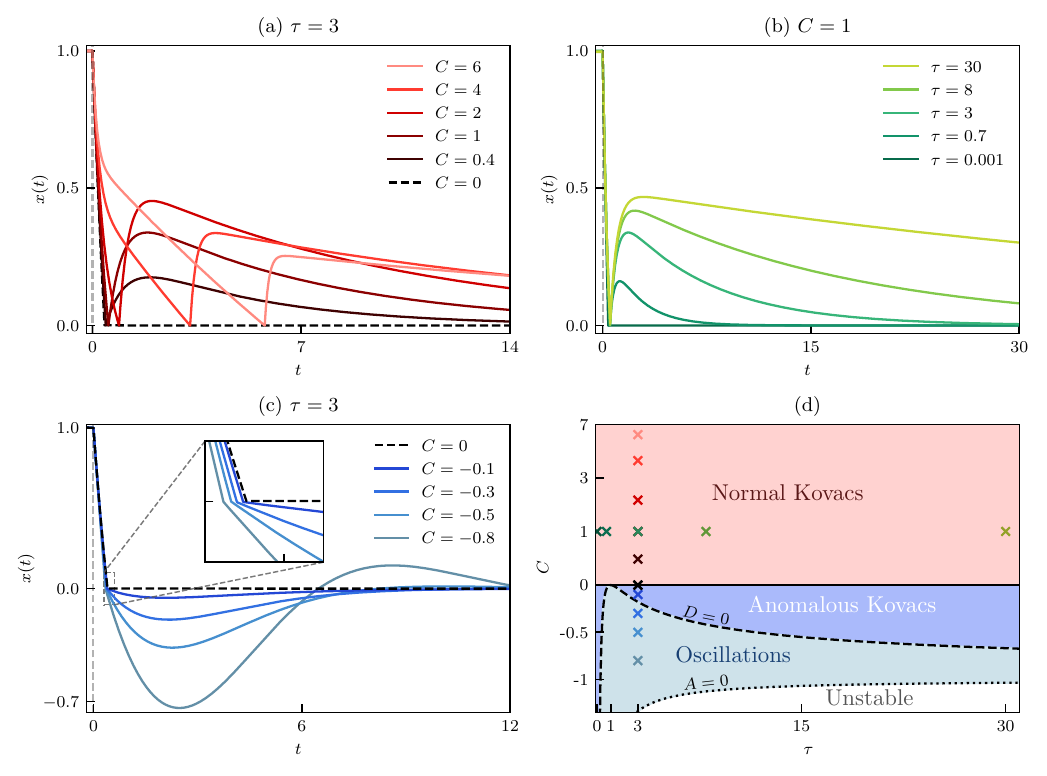}
	\caption{Kovacs curves of a monoexponential kernel (Eq.~\eqref{eq:mono}) for different parameter sweeps. (a) Sweep over a positive memory strength $C$ ($f_1=1,  {f}_2=2,  {\tau}=3$). Here the Kovacs effect appears. The higher $C$, the slower the long-time relaxation. The hump grows until $C\approx2$ and then decreases again. For $C=0$ the hump vanishes.
(b) Sweep over the memory time $ {\tau}$ ($C=1, f_1=1,  {f}_2=2$). For $ {\tau}>0$ the Kovacs effect appears. The hump grows with $ {\tau}$.
(c) Sweep over a negative memory strength $C$ ($f_1=1,   {f}_2=2,  {\tau}=3$). For small $|C|$ exactly one minimum appears after the waiting time, then the system relaxes toward the final stationary state. This is the anomalous Kovacs effect. The minimum disappears for $C \to 0$. When $|C|$ becomes larger the minimum becomes more pronounced and a transition to an oscillatory regime is visible, as in a harmonic oscillator. However, at the switching times kinks appear.
(d) Dynamical regimes of the dimensionless monoexponential
model. Note that the positive $C$-axis is logarithmic, while the negative part is linear. Writing $A=1+ {\tau}(1+C)$ and
$D=A^2-4 {\tau}$, asymptotic stability requires $A>0$.
Within this stable region, relaxation is nonoscillatory
for $D>0$, critically damped for $D=0$, and oscillatory
for $D<0$. The boundary $A=0$ corresponds to undamped
oscillations; for $A<0$, the dynamics is unstable.
Positive $C$ produces a normal Kovacs maximum, whereas
negative $C$ in the stable nonoscillatory regime produces
a single anomalous minimum. At $C=0$, the memory and
the Kovacs hump vanish.}\label{fig:parameter_sweep}
\end{figure*}

\section{Exponential memory: modes, feedback and anomalous response}
\label{sec:multiexp}
Having identified a general class of kernels that produces
a normal Kovacs hump, we now focus on finite sums of exponentials.
These kernels admit a finite-dimensional Markovian embedding
and an explicit relaxation-mode representation, making them
useful both for analytical calculations and for fitting data.

To simplify the calculations, we make the GLE from Eq.~\eqref{eq:gle} dimensionless with the characteristic length and time scales

\begin{equation}
    x_0 := \frac{f_1}{k}, \qquad t_0 := \frac{\gamma}{k}.
\end{equation}

Now, dimensionless variables can be defined as

\begin{equation}
    \hat{t} = \frac{t}{t_0},\qquad \hat{x}=\frac{x}{x_0}, \qquad \hat{f}=\frac{f}{f_1}
\end{equation}
and the GLE becomes

\begin{equation}
	\dot{\hat{x}}(\hat{t}) = -\hat{x}(\hat{t}) - \int_{0}^{\hat{t}} \hat{K}(\hat{t}-\hat{t}') \dot{\hat{x}}(\hat{t}') d\hat{t}' + \hat{f}(\hat{t}),
	\label{eq:gle_dimensionless} 
\end{equation}
with the dimensionless memory kernel $\hat{K}(\hat{t}) = \frac{ t_0}{\gamma} K(t_0\hat{t})$. By this choice of dimensionless variables, the dimensionless initial force is always $\hat f_1 = 1$ by definition. Note that we still use $\hat f_1$ instead for clarity.
Dots on dimensionless variables denote derivatives with respect
to $\hat{t}$. We also define the dimensionless memory times
$\hat{\tau}_i=\tau_i/t_0$. 

For clarity, all hats are from now on omitted and, unless stated otherwise, only dimensionless variables are considered.

In the following we use the multiexponential kernel
\begin{align}
	& {K}( {t}) =	\sum_{i=1}^N C_i e^{- {t}/ {\tau}_i} \Theta( {t}),\\
	&\qquad  {\tau}_1> {\tau}_2>\cdots> {\tau}_N>0 \label{eq:multiexp}
\end{align}
with $N$ memory times $\tau_i$.
 $\Theta( {t})$ is the Heaviside step function which ensures causality. For $C_i>0$, this kernel belongs to the completely monotone
class discussed above and therefore produces a normal Kovacs
hump. Below, we also consider negative amplitudes to investigate
anomalous and oscillatory responses. 
Negative friction-memory contributions have been reported for instance
for probes in active baths~\cite{Shea2024} and driven
colloids in viscoelastic fluids~\cite{Berner2018} or in coupled nonreciprocal oscillators~\cite{Loos2020,Doerries2021,LeilaPaper}.  
Positive memory kernels arise, for example, in descriptions
of trapped particles in viscoelastic baths~\cite{Vaidya2025} or in the dynamics of the end-to-end
vector of a finite Rouse chain~\cite{Tian2022}.

 \subsection{Response function and Markovian embedding}
For positive amplitudes, $C_i>0$, and distinct positive memory
times, the response function is a positive linear combination
of $N+1$ exponentially decaying modes:
\begin{equation}
     {\chi}( {t})
    =\sum_{k=0}^{N} {a}_k
    e^{- {\lambda}_k {t}},
    \qquad  {t}\geq0.
    \label{eq:response_multiexp}
\end{equation}
The coefficients satisfy $ {a}_k>0$, and the relaxation rates
interlace with the inverse memory times:
\begin{equation}
    0< {\lambda}_0< {\tau}_1^{-1}
    < {\lambda}_1< {\tau}_2^{-1}
    <\dots< {\tau}_N^{-1}< {\lambda}_N.
\end{equation}
For details of the proof, see Appendix~\ref{sec:multiexp_solution}. The $N$ auxiliary variables together with the observable produce
these $N+1$ coupled relaxation modes. Their relaxation times
depend jointly on the memory parameters and the bare relaxation
time $t_0=\gamma/k$; in general, none coincides with
an individual memory time.

The GLE with the multiexponential kernel is equivalent to
the Markovian system
\begin{align}
    \dot{ {x}}
    &=-\left(1+\sum_{i=1}^{N}C_i\right) {x}
      +\sum_{i=1}^{N}C_i {z}_i+ {f},
    \\
     {\tau}_i\dot{ {z}}_i
    &=- {z}_i+ {x},
    \qquad i=1,\dots,N,
    \label{eq:markov_z}
\end{align}
with initial conditions $ {z}_i(0)= {x}(0)$.
Each auxiliary variable is an exponentially smoothed version
of $ {x}$, following it with a characteristic time
$ {\tau}_i$. Indeed,
\begin{equation}
     {x}( {t})- {z}_i( {t})
    =\int_0^{ {t}}
    e^{-( {t}- {t}')/ {\tau}_i}
    \dot{ {x}}( {t}')\,d {t}',
\end{equation}
so substitution into the first equation recovers the GLE.
This embedding remains valid for negative amplitudes $C_i$,
although the positive-spectrum results above then need not hold.

Such coupled systems admit a feedback
interpretation~\cite{Loos2020, LeilaPaper}. In this representation,
$ {x}$ drives each $ {z}_i$ positively, while the feedback
from $ {z}_i$ to $ {x}$ has the sign of $C_i$.
Consequently, positive and negative $C_i$ correspond to positive
and negative feedback loops, respectively. 

\subsection{A minimal model for normal and anomalous
Kovacs responses}
\label{sec:normal_vs_anomalous}

A single exponential relaxation (no memory kernel) cannot produce a Kovacs
hump under the matching protocol. The simplest extension
within our GLE framework is a monoexponential memory
kernel, adding one decay mode and corresponding to one auxiliary variable, 
\begin{equation}
      K(  t)
    =C e^{-  t/ \tau}\Theta(  t),
    \qquad  \tau>0.
    \label{eq:mono}
\end{equation}
 Its Laplace transform is
\begin{equation}
      K(  s)=\frac{C}{  s+1/ \tau},
    \label{eq:kernel_laplace}
\end{equation}
giving the response function
\begin{equation}
     \chi(  s)
    =\frac{1+  s \tau}
    { \tau  s^2+A  s+1},
    \qquad A=1+ \tau(1+C).
    \label{eq:chimon}
\end{equation}
The two rates are
\begin{equation}
     \lambda_{0,1} = \frac{A\mp \sqrt{D}}{2 \tau},
    \qquad D=A^2-4 \tau,
    \label{eq:rates}
\end{equation}
and the poles are $- \lambda_{0,1}$.
Asymptotic stability requires $A>0$; within this region,
$D>0$, $D=0$, and $D<0$ describe nonoscillatory,
critically damped, and oscillatory relaxation, respectively.
At $C=0$, a pole cancels against the numerator, leaving
single-exponential relaxation and no hump.

The sign of the initial Kovacs response follows directly
from the embedding. At the matching switch,
$  x(  t_w)=0$ and $  f(  t_w^+)=0$, so
\begin{equation}
    \dot{  x}(  t_w^+)=C  z(  t_w).
    \label{eq:kovacs_sign}
\end{equation}
For the cooling-like protocol (with initial downward relaxation), $x$ remains positive
before its first zero crossing. Its exponentially smoothed
counterpart therefore satisfies $  z(  t_w)>0$.
Thus $C>0$ produces an upward departure and a normal hump, tuneable by $C$ and $\tau$, cf. Fig.~\ref{fig:parameter_sweep}(a) and (b), respectively; 
whereas $C<0$ produces a downward departure and an anomalous hump, cf. Fig.~\ref{fig:parameter_sweep}(c).  In the stable
regime with real rates, the latter yields a single
anomalous minimum, including the critically damped case.
Complex rates instead produce damped oscillations.
The regimes are summarized in
Fig.~\ref{fig:parameter_sweep}(d) and
Table~\ref{tab:kovacs_regimes}, including the undamped
boundary and unstable region.

\begin{table*}[ht!]
\centering
\caption{Dynamical regimes of the monoexponential GLE with
$ {\tau}>0$. The characteristic polynomial is
$P( {s})= {\tau} {s}^{2}+A {s}+1$, where
$A=1+ {\tau}(1+C)$ and $D=A^{2}-4 {\tau}$.
Decay rates are the negatives of the poles.
Normal and anomalous refer to the cooling-like force
protocol defined in Sec.~\ref{sec:formalism}. For a graphical illustration, see also Fig.~\ref{fig:parameter_sweep}(d).}
\label{tab:kovacs_regimes}
\begin{tabular}{lll}
\hline
Conditions & Relaxation spectrum & Kovacs response \\
\hline
$C>0$
& Two distinct positive decay rates
& Normal maximum \\

$C=0$
& One observable rate after pole cancellation
& No hump \\

$C<0,\ A>0,\ D>0$
& Two distinct positive decay rates
& Single anomalous minimum \\

$C<0,\ A>0,\ D=0$
& Repeated positive decay rate
& Critically damped anomalous minimum \\

$A>0,\ D<0$
& Complex-conjugate rates with positive real parts
& Damped oscillations \\

$A=0$
& Purely imaginary rates
& Undamped oscillations \\

$A<0$
& Growing modes
& Unstable; no relaxation to a stationary state \\
\hline
\end{tabular}
\end{table*}

Equation~\eqref{eq:kovacs_sign} makes the physical distinction between the normal and the anomalous effect
transparent: the direction of the response is set by the
hidden contribution remaining when the observed position
has been matched. 
Within this monoexponential embedding, the direction of the initial post-switch response identifies the sign of the feedback from the auxiliary variable to the observable. Changing the perspective, within a feedback context~\cite{Loos2020,LeilaPaper} one finds that an anomalous Kovacs always indicates nonreciprocal feedback coupling.

An anomalous minimum alone, however,
does not identify its microscopic origin. We next compare
this memory mechanism with that of an unobserved velocity, that is, originating from inertial effects. 

\subsection{Anomalous Kovacs response and inertia}
\label{sec:inertia_vs_memory}

For the monoexponential model, eliminating the auxiliary
variable from Eq.~\eqref{eq:markov_z} gives an oscillator-like
equation in dimensionless variables:
\begin{equation}
    m_{\mathrm{eff}}\ddot{ {x}}
    +\gamma_{\mathrm{eff}}\dot{ {x}}
    + {x}
    = {f}+ {\tau}\dot{ {f}},
    \label{eq:oscillator}
\end{equation}
with dimensionless effective coefficients
\begin{equation}
    m_{\mathrm{eff}}= {\tau},
    \qquad
    \gamma_{\mathrm{eff}}=1+ {\tau}(1+C).
    \label{eq:effective}
\end{equation}
Thus, in the absence of noise, the GLE has exactly the same two-mode relaxation
spectrum as a damped harmonic oscillator, with the difference that the external protocol
enters through the differentiated combination $ {f}+ {\tau}\dot{ {f}}$. Hence, {\it this is not the conventional harmonic oscillator}. Importantly, for the Kovacs protocol, the derivative $\dot{ {f}}$ generates impulsive
contributions at the switching times, $\Delta \dot{   x} = \Delta   f$. These produce the characteristic
kinks of the overdamped GLE trajectory, see inset in Fig.~\ref{fig:parameter_sweep}(c). In contrast, a genuinely inertial
oscillator subjected to a finite force step has a continuous velocity, as we demonstrate below. 

\begin{figure}[tb]
    \centering \includegraphics[width=\linewidth]{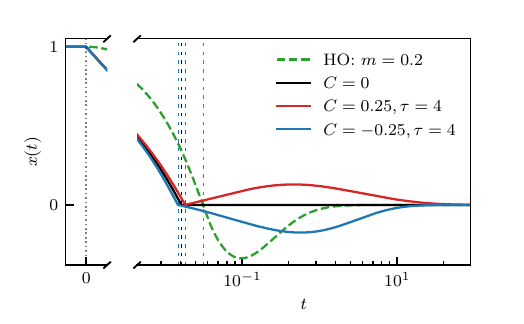}
    \caption{
    Comparison of Kovacs responses for the force protocol
    $f_1\to-f_2\to0$, with $f_1,f_2>0$ for the conventional finite-mass oscillator in the overdamped regime (HO), the massless and memoryless HO (GLE with $C=0$), and the massless GLE with nonvanishing memory ($C\neq 0$). All models have the same stationary position before the first force
switch at $t=0$. The time axis is broken to show this initial state
alongside the subsequent relaxation. Positive times are plotted on
a logarithmic scale. The thin dashed lines mark each model's matching
time $t_w$, when $x(t_w)=0$ and the force is switched to zero. For $C<0$, the effective friction is reduced and the switch occurs earlier than it does at \(C=0\). $C>0$ makes the effective friction larger and the switch occurs later.
    The massless memory-free oscillator remains at zero after the switch and displays no memory.
    The finite-mass oscillator, chosen in the overdamped
    regime $1>4m$, develops an anomalous minimum
    because its velocity remains negative at the switch.
    The massless GLE with positive mono-exponential memory
    develops a normal maximum, while a negative memory in the nonoscillatory regime produces the anomalous minimum. 
    The three nontrivial responses thus originate from hidden
    dynamical variables. The velocity of the finite-mass oscillator is continuous at both
force switches. In the massless GLE, the velocity jumps at $t=0$
and $t=t_w$, producing kinks in $x(t)$.}
    \label{fig:kovacs_comparison}
\end{figure}

For comparison with a conventional finite-mass oscillator, we fix $\gamma$ and $k$ in all examples and use the same dimensionless variables and the corresponding dimensionless mass $m$.
The distinction is illustrated in Fig.~\ref{fig:kovacs_comparison}.
For the simple, memory-free, strictly massless oscillator,
$\dot{x}=-x+f$, matching the position to its final
stationary state value also brings the mean dynamics to rest:
after the switch, $x(t_w)=0$ and $f=0$ imply, as expected,  $x(t)=0$, and thus no memory.
For a finite-mass oscillator (simply adding $m$), matching the position does not
match the full dynamical state. Even in the overdamped regime,
$1>4m$, the velocity at the switching time remains
negative. The particle therefore continues below its final
stationary position before returning to it, producing an
anomalous-Kovacs-like minimum as a memory effect in observable $x$. In contrast, the massless GLE but with
nonvanishing positive exponential memory reverses its motion immediately
after the switch and produces a normal Kovacs maximum. Conversely, a negative exponential memory produced the anomalous Kovacs hump with a clearly identifiable kink at the switching time.
These classifications refer to the cooling-like protocol (with first downward relaxation)
specified in Sec.~\ref{sec:formalism}.

When velocity is unobserved, its persistence constitutes
memory in the reduced position description: identical
positions can lead to different subsequent motion under
the same forcing. The full position--velocity dynamics,
however, is local in time. This dependence on the retained
variables illustrates how eliminating dynamical degrees
of freedom generates effective memory~
\cite{LapollaGodec2019,Schilling2022,Zwanzig2001},
as also discussed for time-inhomogeneous processes in hysteresis~\cite{MemoryHysteresis}.

The distinction between inertia-driven persistence effects and the memory in our overdamped GLE model provides two experimentally accessible diagnostics. First,
the switching response differs: the overdamped GLE can exhibit a discontinuity in
$\dot{x}$, whereas an inertial coordinate has continuous velocity. This requires ideal force steps and sufficiently resolved switching dynamics. Second,
the number of independent relaxation modes constrains the hidden dynamics.
For the linear, time-invariant overdamped GLE model, a monoexponential kernel produces two relaxation modes, while a kernel
containing $N$ independent exponential timescales produces $N+1$ modes.
Observation of additional independent modes therefore requires a hidden
sector more complex than just a single inertial degree of freedom.

\section{Characterizing the Kovacs hump}
\label{sec:characterizing_the_hump}

\begin{figure*}[htb]
    \centering
    \includegraphics[width=0.75\linewidth]{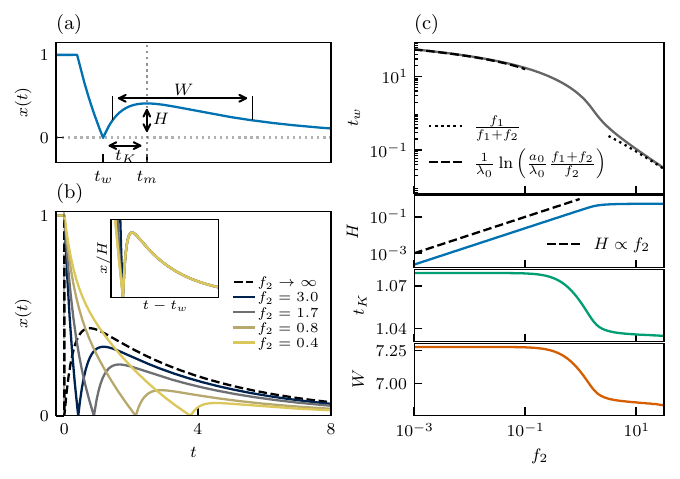}
    \caption{
    Characterization of the normal Kovacs hump with fixed memory parameters and a variable intermediate force $f_2$. In all cases, $f_1=1.$
    (a)~Illustration of waiting time $  t_w$, peak delay $  t_K$,
    height $H$, and full width at half maximum $W$.
    (b)~Exemplary Kovacs responses for different intermediate forces $  f_2$
    with a monoexponential kernel, $C= \tau=1$. The inset shows the master curve on which all humps collapse when normalized by their height and shifted by $t_w$. For large intermediate forces the hump converges to the limit given by Eq.~\eqref{eq:x_inf} and leading to saturating hump height. The convergence of the hump occurs for general multiexponential kernels with $N>0$. 
    (c)~Force dependence of the hump parameters for a biexponential kernel with
    $C_1=C_2=1$, $ \tau_1=3$, and $ \tau_2=2$.
    In the two force limits, the waiting time $t_w$ is well described by~Eq.~\eqref{eq:tw_large_quench} and~Eq.~\eqref{eq:tw_small_quench}.
    The height $H$ grows with the predicted linear law, $H\propto f_2$, Eq.~\eqref{eq:Hpropf2}, at small forces and saturates
    at large forces; the peak delay $t_K$ and width $W$ approach
    generally different plateaus in the two limits, see Eq.~\eqref{eq:x_inf} and discussion after Eq.~\eqref{eq:x_small}. This is different for a monoexponential kernel. There the width and peak delays are independent of $f_2$, see Eq.~\eqref{eq:monoexp_factorized}.
    }
    \label{fig:hump_analysis}
\end{figure*}

We now ask how the hump shape depends on the underlying
memory and force protocol.  We characterize the hump by its peak delay $  t_K$ (with respect to switching time), the hump
height $H=  x(  t_w+  t_K)$ at $t_m=t_w+  t_K$, and full width at half maximum $W = t_2 - t_1$ with $x(t_{1,2}) = H/2$ and $t_w < t_1 < t_2$; see Fig.~\ref{fig:hump_analysis}(a). First we show how the hump changes by varying the intermediate force for fixed memory parameters in subsections~\ref{sec:mono} and \ref{sec:limitforce}, before we keep the force levels fixed and vary the memory parameters in subsection~\ref{sec:significance}. In each case, matching
at $x(t_w)=0$ determines the waiting time.
Throughout this section, we consider positive exponential kernels with distinct memory times, which
produce a single normal hump.

For $N$ exponential contributions in the kernel, the resulting $N+1$ modes in the response function have positive coefficients $  a_l$,
ordered rates $0< \lambda_0<\cdots< \lambda_N$,
and satisfy
\begin{equation}
    \sum_{l=0}^{N}\frac{  a_l}{ \lambda_l}=1,
    \qquad
    \sum_{l=0}^{N}  a_l=1.
    \label{eq:normalization_identities}
\end{equation}
Starting from $  x=  f_1$, define the modal relaxation contributions
\begin{equation}
    I_l(  t)=\frac{  a_l}{ \lambda_l}
    \left[
        (  f_1+  f_2)e^{- \lambda_l  t}
        -  f_2
    \right]. \label{eq:def_Il}
\end{equation}
During the waiting stage, the system response is given by
$  x(  t)=\sum_l I_l(  t)$, and the matching
condition is
\begin{equation}
    \sum_{l=0}^{N}I_l(  t_w)=0.
    \label{eq:waiting_time_cond}
\end{equation}
After the force is switched to zero, the response is
\begin{equation}
      x(  t_w+u)
    =\sum_{l=0}^{N}I_l(  t_w)e^{- \lambda_lu},
    \qquad u\geq0,
    \label{eq:response_multiexp_sec3}
\end{equation}
where $u$ is dimensionless elapsed time.
At matching, positive slow-mode contributions cancel
negative fast-mode contributions. The latter subsequently
decay more rapidly, producing the hump.
The maximum position $x(t_w+t_K$) gives the peak delay $t_k$, which satisfies
\begin{equation}
    \sum_{l=0}^{N} \lambda_l I_l(  t_w)
    e^{- \lambda_l  t_K}=0.
    \label{eq:max_cond}
\end{equation}
With the height $H=  x(  t_w+  t_K)$, also the width $W$ can be calculated. All these quantities are dimensionless.

\subsection{Monoexponential kernel}
\label{sec:mono}
For one kernel component, the matching condition gives \(I_0(t_w)=-I_1(t_w)\). Hence the hump is
\begin{equation}
      x(  t_w+u)
    =I_0(  t_w)
    \left(e^{- \lambda_0u}-e^{- \lambda_1u}\right). \label{eq:monoexp_factorized}
\end{equation}
The protocol changes only the amplitude: the normalized
shape $x(t_w+u)/H$, width, and peak delay
\begin{equation}
      t_K=
    \frac{\ln( \lambda_1/ \lambda_0)}
    { \lambda_1- \lambda_0}
\end{equation}
are independent of $  f_2$~\cite{Prados2010}.
Exemplary Kovacs responses with their common master curve for different intermediate
forces $f_2$ with a monoexponential kernel, $C= \tau = 1$ are shown in Fig.~\ref{fig:hump_analysis}(b).

For the present GLE, a measurement of the relaxation rates directly leads to
the kernel parameters:
\begin{equation}
     \tau=\frac{1}{ \lambda_0 \lambda_1},
    \qquad
    C= \lambda_0+ \lambda_1-1
      - \lambda_0 \lambda_1. \label{eq:rates_memory}
\end{equation}
Thus a shape fit determines the memory strength and time
if the system timescale $\gamma/k$ is known.

\subsection{Limiting force regimes}
\label{sec:limitforce}
Now consider a positive multiexponential kernel.  
At fixed kernel parameters, the response
approaches simple limiting laws for very small or very large intermediate forces. Most of the results in this subsection were already established in the linear response analysis of Prados and Brey~\cite{Prados2010} or are direct implications of their work. For convenience of the reader we present and illustrate them for the first time under the special viewpoint of an underlying exponential memory kernel.  A new contribution from our side in this subsection is the proof that for an exponential memory the peak delay is independent of the intermediate force if and only if the kernel is monoexponential.

For large force jumps, $ f_2/  f_1\gg1$, when the waiting time is short enough that
$ \lambda_l  t_w\ll1$ for all the modes,
expanding Eq.~\eqref{eq:def_Il} to first order, gives with the matching condition and Eq.~\eqref{eq:normalization_identities}
\begin{equation}
      t_w\simeq 
    \frac{  f_1}{  f_1+  f_2}
    \label{eq:tw_large_quench}
\end{equation}

and thus

\begin{equation}
    I_l(t_w)\simeq f_1 \frac{a_l}{\lambda_l} (1-\lambda_l).
\end{equation}
The post-switch response approaches the limit
\begin{equation}
      x_\infty(u)=
      f_1\sum_{l=0}^{N}
    \frac{  a_l}{ \lambda_l}
    (1- \lambda_l)e^{- \lambda_lu}.
    \label{eq:x_inf}
\end{equation}
This limiting curve is shown in Fig.~\ref{fig:hump_analysis}(b) exemplary for a monoexponential kernel. As a consequence of this convergence, $H$, $W$, and $  t_K$ saturate in the large force limit.

For small intermediate forces,  $  f_2/  f_1\ll1$ and the waiting time becomes long.
The slowest mode then dominates the waiting-stage relaxation
when the contributions of the fast modes are suppressed,
\begin{equation}
    \frac{  a_l/ \lambda_l}
         {  a_0/ \lambda_0}
    e^{-( \lambda_l- \lambda_0)  t_w}\ll1,
    \qquad l>0. \label{eq:cond_large_limit}
\end{equation}
Then $e^{-\lambda_l t_w}~\simeq 0$ such that

\begin{equation}
    I_l(t_w) \simeq -f_2 \frac{a_l}{\lambda_l},\qquad l>0.
\end{equation}

The matching condition then yields with Eq.~\eqref{eq:normalization_identities}
\begin{equation}
      t_w\simeq
    \frac{1}{ \lambda_0}
    \ln\left[
        \frac{  a_0}{ \lambda_0}
        \frac{  f_1+  f_2}{  f_2}
    \right], \label{eq:tw_small_quench}
\end{equation}
and the post-switch response becomes
\begin{equation}
      x(  t_w+u)\simeq
      f_2\sum_{l=1}^{N}
    \frac{  a_l}{ \lambda_l}
    \left(e^{- \lambda_0u}
          -e^{- \lambda_lu}\right). \label{eq:x_small}
\end{equation}
Taking the time derivative and setting the equation to zero gives an $f_2$ independent equation for the peak delay, so $t_K$ approaches a constant. Eq.~\eqref{eq:x_small} then directly gives

\begin{equation}
H\simeq
 f_2\sum_{l=1}^N
\frac{ a_l}{\lambda_l}
\left(
e^{-\lambda_0 t_K}
-e^{-\lambda_l t_K}
\right),\label{eq:Hpropf2}  
\end{equation}

so that $H\propto\hat f_2$.
Thus the normalized shape $x(t_w+u)/H$ is again force independent to leading order,
so $W$ too approaches a constant.

Further combining the waiting-time scaling for small $f_2$; Eq.~\eqref{eq:tw_small_quench}; with the height scaling $H\propto f_2$, by using $\frac{f_2}{f_1+f_2}\simeq\frac{f_2}{f_1}$ , gives
\begin{equation}
    H(  t_w)\propto e^{- \lambda_0  t_w}
\end{equation}
for small intermediate forces. The asymptotic slope of $\ln H$ versus $  t_w$ therefore
identifies the slowest observable relaxation rate when
$  f_2$ is varied at otherwise fixed parameters.
This coupled-system rate is not directly an inverse
kernel memory time; recovering the latter requires
a kernel model and further information from the response.

\begin{figure}
    \centering
\includegraphics[width=\linewidth]{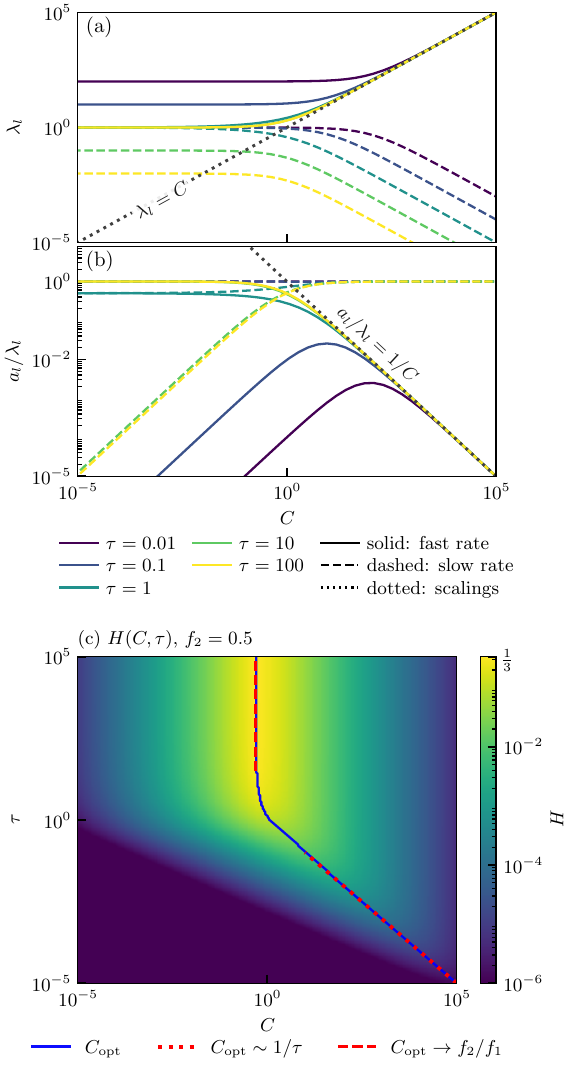}
    \caption{Competition between relaxation-rate separation
and modal weights produces an optimal memory strength. (a) Dependence of the relaxation rates $\lambda_l$ and (b) weights $a_l/\lambda_l$ on the memory parameters $C$ and $\tau$. Solid and dashed lines denote the fast ($l=1$) and slow modes ($l=0$); dotted lines indicate the large-$C$ scalings. The weights satisfy $a_0/\lambda_0+a_1/\lambda_1=1$. As $C\to0$ at fixed $\tau\ne1$, the rates approach $1$ and $1/\tau$, and the mode approaching $1$ takes unit weight. At $\tau=1$, both rates instead coalesce at $1$ while the weights approach $1/2$; in either case the response becomes effectively single exponential. 
    (c) Hump height $H$ dependence on the memory parameters $\tau$ and $C$ for $f_1=1, f_2=0.5$. The blue line shows the values $C_{\mathrm opt}$ for a given memory time which maximize the hump. For large or small memory time that follows the asymptotic scalings given in Eq.~\eqref{eq:copt_long}  and Eq.~\eqref{eq:Copt_short} respectively. For the given protocol the asymptotic maximum height is $1/3$, see again Eq.~\eqref{eq:copt_long}. In Fig.~\ref{fig:parameter_sweep}(a) the magnitude of the intermediate force is larger, therefore the largest hump is higher and appears for a different optimal $C$.
    }
\label{fig:rates_and_amplitudes}
\end{figure}

Fig.~\ref{fig:hump_analysis}(c) shows the hump characteristics dependent on the intermediate force exemplary for a biexponential kernel. Both the peak delay and the width approach different plateaus in the two force limits. More generally, Appendix~\ref{sec:proof_tk_not_constant} shows that the peak delay must vary across the protocol family whenever the kernel contains more than one distinct memory time.
So a protocol independent peak delay is a diagnosis for a monoexpoential memory. Weak additional or similar modes or
a restricted force range can nevertheless make deviations
experimentally unresolvable.

\subsection{Hump scaling for strong and weak memory}
\label{sec:significance}

Now, we keep the force levels fixed and consider a monoexponential kernel with variable memory parameters.
First recall that Figure~\ref{fig:parameter_sweep}(a) shows that stronger
memory does not always produce a larger hump, whereas
panel~(b) shows an increase with the memory time. How can that be explained and what memory strength maximizes the hump height?
We consider in the following variable $C, \tau>0$ and
fixed finite forces $f_1,f_2>0$.
All the following scalings are derived in Appendix~\ref{sec:asymptotes}.

At matching, the positive slow contribution and the
negative fast contribution cancel. After the switch,
the negative contribution decays faster, leaving a
positive hump, see Eq.~\eqref{eq:monoexp_factorized}. A pronounced hump does not only need two distinct rates, so that the difference $e^{-\lambda_0 u} - e^{-\lambda_1 u}$ has a significant maximum, but also two high enough modal weights $\frac{a_l}{\lambda_l}$, so that the matching amplitude $I_0(t_w)=-I_1(t_w)$ is significant.

As $C\to0$, relaxation becomes single exponential
and the hump vanishes.
Increasing $C$ separates the rates, which is shown in Fig.~\ref{fig:rates_and_amplitudes}(a), but this alone
does not guarantee a large hump.
At large $C$ and fixed $\tau$, the fast mode carries
little weight, going as $\frac{a_1}{\lambda_1} \sim \frac{1}{C}$, that is shown  in Fig.~\ref{fig:rates_and_amplitudes}(b). During the waiting-stage, fast relaxation thus barely
changes the position, so matching requires slow
relaxation. The fast post-switch amplitude is then
of order $f_2 \frac{a_1}{\lambda_1} \sim f_2/C$. Matching fixes the slow amplitude
to the same magnitude, giving $H\sim f_2/C$.
The height therefore vanishes at both extremes and has a maximum in between. 
In Fig.~\ref{fig:rates_and_amplitudes}(c) the height depending on the memory parameters is shown for fixed force levels. For each fixed $\tau$, the height is maximal at an intermediate
strength $C_{\mathrm{opt}}$. The blue curve in
there shows how this strength
varies with $\tau$. We now determine its limits for long and
short memory. 

For long memory, matching can occur during fast
relaxation, while the slow mode has barely changed,
or during slow relaxation, after the fast mode
has relaxed. These two cases give
\begin{equation}
    H\longrightarrow\frac{\min(Cf_1,f_2)}{1+C},
    \qquad \tau\to\infty.
    \label{eq:vc_long_tau_height}
\end{equation}
The branch $Cf_1/(1+C)$ increases with $C$, whereas
$f_2/(1+C)$ decreases. The limiting height is therefore
maximal at
\begin{equation}
    C_{\mathrm{opt}}=\frac{f_2}{f_1},
    \qquad \label{eq:copt_long}
    H_{\mathrm{opt}}=\frac{f_1f_2}{f_1+f_2}
\end{equation}
For short memory, the optimum shifts to stronger
coupling:
\begin{equation}
    C_{\mathrm{opt}}\sim\frac{1}{\tau},
    \qquad
    H_{\mathrm{opt}}\sim\frac{f_2\tau}{4},
    \qquad \tau\to0, \label{eq:Copt_short}
\end{equation}
Here $C\tau$ is the integrated memory strength.
At the optimum, it is comparable to the instantaneous
friction, which is unity in our dimensionless units.
Still, even the optimized hump vanishes as the
memory time tends to zero.
At intermediate memory times, the optimum follows
from the full response. However, the principle is the same.
At given \(\tau\), increasing \(C\) has two competing effects: it separates the relaxation rates, which increases the hump, but eventually reduces the amplitudes remaining at matching, which suppresses it. The optimum balances these effects.

\begin{table*}[t]
\caption{%
Asymptotic scalings for a positive monoexponential memory
kernel. The forces $f_1,f_2>0$ and the other kernel
parameter are held fixed and finite in each limit.
All quantities are dimensionless.
Here $W_0(\tau)$ is the FWHM of
$|e^{-u}-e^{-u/\tau}|$ for $\tau\ne1$.
At $\tau=1$, the small-$C$ limits are $t_K\to1$
and $W\simeq2.4$. The scalings are derived in Appendix~\ref{sec:scaling} and visualized in Fig.~\ref{fig:memory_scalings}, also in Appendix~\ref{sec:scaling}.
}
\label{tab:kovacs_scalings}
\centering
\setlength{\tabcolsep}{10pt}        
\renewcommand{\arraystretch}{1.5}  

\begin{tabular}{lccc}
    \hline
    Limit & $H$ & $t_K$ & $W$ \\[3pt]
    \hline
    \noalign{\vskip4pt}

    $\tau\to0$
        & $\sim f_2C\tau^2$
        & $\sim\tau\ln(1/\tau)\;\to0$
        & $\to\ln2$
        \\[6pt]

    $\tau\to\infty$
        & $\to\dfrac{\min(Cf_1,f_2)}{1+C}$
        & $\sim\dfrac{\ln[(1+C)^2\tau]}{1+C}
           \;\to\infty$
        & $\sim(1+C)\tau\ln2$
        \\[6pt]

    $C\to0$
        & $\propto C$
        & $\to\dfrac{\tau\ln\tau}{\tau-1}$
        & $\to W_0(\tau)$
        \\[6pt]

    $C\to\infty$
        & $\sim\dfrac{f_2}{C}$
        & $\sim\dfrac{\ln(C^2\tau)}{C}\;\to0$
        & $\sim C\tau\ln2$
        \\[6pt]

    \hline
\end{tabular}
\end{table*}

Also the scalings of the width $W$ and peak delay $t_K$ with large or small memory parameters are insightful. Tab.~\ref{tab:kovacs_scalings} gives the scalings when one kernel parameter is varied and the other is held fixed. Appendix~\ref{sec:asymptotes} gives the derivations and illustrates
these limits in Fig.~\ref{fig:memory_scalings}.

At fixed $\tau$ with $C\to0$, the width and the peak delay become constant since the two rates approach the constant values $1$ and $1/\tau$. 
For $C\to \infty$ the width diverges, since the slow rate becomes infinitely slow. At the same time the peak delay goes to zero as the other mode becomes extremely fast. 

For fixed $C$ and $\tau \to 0$ the fast rate diverges, so that the peak delay tends to zero. The width then becomes constant as it is dominated by the slowest rate, which approaches one.  For \(\tau\to\infty\), the fast rate approaches \(1+C\), while the slow rate vanishes as \(1/[(1+C)\tau]\). Both the peak delay and the width then diverge.
So both strong memory and long memory broaden the hump, but strong memory moves the peak closer to the switch, while long memory moves it later.

\section{Application to literature data: timescale extraction and predictability}
\label{sec:fitting}

\begin{figure*}[htb]
	\centering
\includegraphics[width=\linewidth]{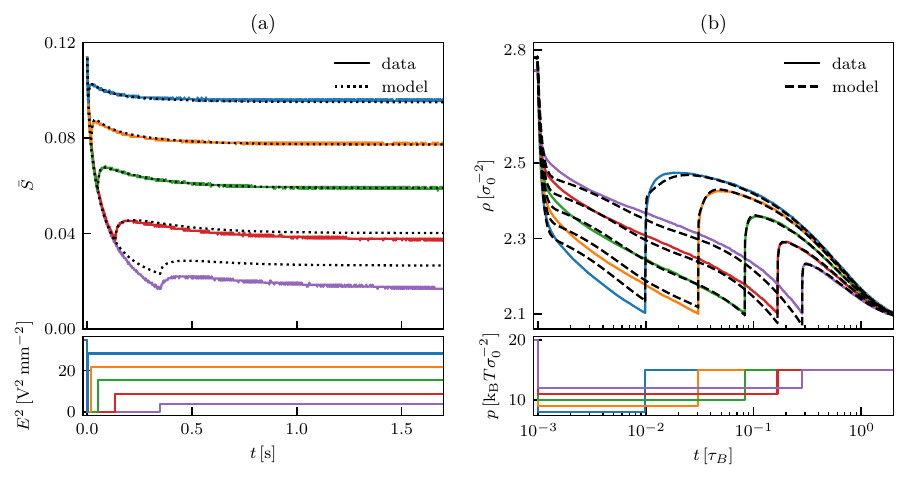}
    \caption{Kovacs curves from literature fitted and predicted by our multiexponential GLE model, Eq.~\eqref{eq:eqfit1} and Eq.~\eqref{eq:eqfit2}. Upper panels show the observables, and lower panels show the corresponding driving protocols. (a) Experimental data for the normalized orientational order parameter \(\bar S\) of a nanoparticle suspension driven by changes in the squared electric field \(E^2\), see Fig.~2(b) in Ref.~\cite{MiguelIbanez2026}. Five different control protocols are displayed in differently colored solid lines. The black dotted curves show the GLE response with a biexponential memory kernel. We fitted the model to the green curve and used the same parameters to predict the other four curves. (b) Particle-resolved Langevin computer simulation data of the number density \(\rho\) of responsive colloids under various pressure changes, see Fig.~4 in Ref~\cite{Groh2025}. The black dashed curves show the GLE response with a triexponential memory kernel. Again the parameters are fitted only to the green dataset; the remaining colored datasets validate the model under different protocols without refitting intrinsic GLE parameters. Time is measured in seconds in (a) and in Brownian diffusion times \(\tau_B=\sigma_0^2/D_{\mathrm T}\) in (b), where \(\sigma_0\) is the reference particle size and \(D_{\mathrm T}\) the translational diffusion coefficient. In both cases the waiting times were used from the data and not predicted by the GLE. Fitted parameters and derived relaxation times are listed in Tab.~\ref{tab:fitted_parameters}.
} \label{fig:fit}
\end{figure*}
We now extract memory kernels from data and examine whether a kernel inferred from one Kovacs protocol also describes the response to other protocols. We consider two examples. 

In the experiments shown in Fig.~\ref{fig:fit}(a), an alternating
electric field aligns non-spherical nanoparticles suspended in
water. When the field is switched off, smaller particles lose their
alignment faster than larger ones. The mean orientational order
$\bar S$ can therefore reach its final value at the second switch while
individual size classes still retain too much or too little
alignment for that field~\cite{MiguelIbanez2026}.

Figure~\ref{fig:fit}(b) shows Brownian dynamics simulations of a
dense monolayer of soft colloids whose diameters change in response
to crowding. After the pressure is lowered, the suspension expands
and the particles themselves gradually increase in size. At the
second pressure step, the number density $\rho$ has reached its
target, but the mean particle size is still relaxing~\cite{Groh2025}. For each system, only the green dataset in~Fig.~\ref{fig:fit} is used to fit the model. The remaining datasets serve as validation: the control protocol is changed while all fitted parameters are kept fixed.

Returning to physical units, we describe the measured observable $y$ by the overdamped linear GLE
\begin{equation}
    \gamma\dot y(t)
=-k[y(t)-y_0]
-\int_0^t K(t-t')\dot y(t')\,dt'
+h(t), \label{eq:eqfit1}
\end{equation}

with

\begin{equation}
K(t)=\sum_{i=1}^{N}C_{i}e^{-t/\tau_{i}} \,\Theta(t).    \label{eq:eqfit2}
\end{equation}

All coefficients are fitted and remain constant throughout each protocol and across the validation datasets. The initial state is stationary, with vanishing mean memory force. The stationary response is therefore $y_{\mathrm{s}}(h)=y_0+h/k$. Here, $k$ and $\gamma$ are effective coefficients whose units depend on the observable and its drive.
We resampled the data onto a uniform time grid by linear interpolation with $\Delta t=10^{-4}\,\mathrm{s}$ and a fitting range from $0$ to $1.7\,$s for the nanoparticles and $\Delta t=10^{-5}\,\tau_{\mathrm{BD}}$ and a fitting range from $0$ to $2\,\tau_{\mathrm{BD}}$ for the responsive colloids.
For each trial parameter set, we solved the GLE in the frequency domain
and obtained the time trace by inverse fast Fourier transform. We fitted
this trace to the data by bounded nonlinear least squares using
\texttt{scipy.optimize.curve\_fit}.

In the nanoparticle experiment, only a few measurements sampled the
initial equilibrium plateau. To better constrain its level, we assigned
a weight of ten to each of the first ten squared residuals and a weight
of one to all others. For the responsive colloids, we used uniform
weights because both weighting schemes gave visually similar fits.

For the nanoparticle suspension, $y=\bar S$ is the normalized orientational order parameter, measured through optical birefringence; $\bar S=0$ denotes random orientation and \(\bar S=1\) saturated alignment. We use $h(t)=E^2(t)$, where $E$ is the root-mean-square electric field, consistent with the induced-dipole coupling. The fitted $y_0$ is an effective intercept. For the colloids, $y=\rho$ is the number density and $h(t)=p(t)$ is the applied pressure, again with an offset $y_0$. Time is measured in seconds for the orientation experiments and in Brownian diffusion times, $\tau_B=\sigma_0^2/D_{\mathrm T}$, for the colloids, where $\sigma_0$ is the reference particle size and $D_{\mathrm T}$ the translational diffusion coefficient.

\begin{table}[htb]
    \centering
    \caption{Fitted and calculated parameters for Kovacs responses in  a) the nanoparticle-orientation experiments~\cite{MiguelIbanez2026} using the bi-exponential model and b) the simulated responsive colloid system~\cite{Groh2025} using the tri-exponential model. Fits and predictions are shown in Fig.~\ref{fig:fit}. The relaxation times $\tau_{\mathrm{relax},i}$ are calculated from the poles of the fitted GLE.}
    \label{tab:fitted_parameters}
    \begin{tabular}{lcc}
        \hline
        Parameter & a) Nanoparticles & b) Responsive colloids\\
        \hline
        $k$
            & $350\,(\mathrm{V\,mm^{-1}})^2$
            & $7.2\,k_{\mathrm B}T$ \\
        $\gamma$
            & $7.8\,\mathrm{s}\,(\mathrm{V\,mm^{-1}})^2$
            & $0.002\,\tau_B k_{\mathrm B}T$ \\
        $t_0=\gamma/k$
            & $0.022\,\mathrm{s}$
            & $0.0003\,\tau_B$ \\
        $\tau_1$
            & $0.200\,\mathrm{s}$
            & $0.280\,\tau_B$ \\
        $\tau_2$
            & $0.023\,\mathrm{s}$
            & $0.060\,\tau_B$ \\
        $\tau_3$
            & ---
            & $0.003\,\tau_B$ \\
                    $\tau_{\mathrm{relax},1}$
            & $0.262\,\mathrm{s}$
            & $0.6\,\tau_B$ \\
        $\tau_{\mathrm{relax},2}$
            & $0.06\,\mathrm{s}$
            & $0.07\,\tau_B$ \\
        $\tau_{\mathrm{relax},3}$
            & $0.007\,\mathrm{s}$
            & $0.005\,\tau_B$ \\
        $\tau_{\mathrm{relax},4}$
            & ---
            & $0.0001\,\tau_B$ \\
        $C_1$
            & $85\,(\mathrm{V\,mm^{-1}})^2$
            & $8.6\,k_{\mathrm B}T$ \\
        $C_2$
            & $510\,(\mathrm{V\,mm^{-1}})^2$
            & $2.4\,k_{\mathrm B}T$ \\
        $C_3$
            & ---
            & $7.2\,k_{\mathrm B}T$ \\
        $y_0$
            & $0.016$
            & $0.0\,\sigma_0^{-2}$ \\
        \hline
    \end{tabular}
\end{table}

Fig.~\ref{fig:fit}(a) shows the nanoparticle response for protocols in which the field is first switched off and then restored to different final values. Already a kernel with two exponential components captures the initial decay, the subsequent Kovacs maximum, and the return toward the stationary value. The parameters fitted to the green curve also describe the red and purple validation curves well. Larger deviations occur for the lower final fields, particularly the blue curve, where the model overestimates the late-time order parameter and does not reproduce the post-switch transient quantitatively. The mismatch in the stationary level shows that these deviations cannot be attributed solely to the memory times: the affine relation $\bar S_{\mathrm{s}}=y_0+E^2/k$ also limits the description to a limited field range. Furthermore the assumption of a state and time independent kernel may only hold in a limited regime.

For the colloidal system,~Fig.~\ref{fig:fit}(b), three exponential kernel components already lead to good results. The fit is performed for the green protocol with intermediate pressure $p_2=10\,k_{\mathrm B}T\sigma_0^{-2}$; the other pressure protocols are evaluated without refitting. The model reproduces the main variation in hump height and timing across these validation curves, as well as their approach to the common final density. Deviations remain visible during the waiting stage and near the initial state. However, the agreement is still very good within a few percent even though the used GLE model is just linear and all kernel parameters are assumed to be constant; a very basic model for such a complex system.

We can distinguish three types of timescales which we can extract: the bare intrinsic relaxation time $t_0=\gamma/k$, the kernel memory times $\tau_i$, and the longest observable relaxation times $\tau_{\mathrm{relax},j}$ calculated from the poles of the response function of the fitted GLE. Tab.~\ref{tab:fitted_parameters} summarizes the fitting parameters and calculated relaxation times. The two-component orientation kernel generates three relaxation modes, whereas the three-component colloid kernel generates four. We see that the kernel times span approximately one order of magnitude for orientation $0.023–0.200\,\mathrm{s}$ and two for the colloids $0.003–0.280\,\tau_B$. For the orientation the system timescale is close to the smallest memory time, whereas it is about an order of magnitude shorter than the shortest memory time for the colloid system. The slowest observable relaxation takes approximately $0.262\,\mathrm{s}$ for orientation and $0.6\,\tau_B$ for the colloids. These values exceed the longest kernel times by factors of about $1.3$ and $2.1$, respectively. Relative to \(t_0\), the slowest relaxation is about \(12\) times longer for orientation and of order \(2\times10^3\) times longer for the colloids. This separation shows quantitatively how coupling to the hidden variables slows down the observable response, but its long-time decay cannot be identified directly with an individual kernel memory time.

The agreement across protocols supports a compact effective description of the relaxation, but does not uniquely assign each kernel component to a microscopic process. In the nanoparticle experiments, the broad relaxation spectrum is attributed to polydispersity and the resulting distribution of rotational diffusion coefficients. The fitted kernel summarizes its effect on the measured observable. Individual fitted times may also be sensitive to temporal resolution and parameter correlations. The fits therefore provide model-dependent memory estimates and a test of their transferability between protocols, while microscopic identification and parameter uncertainties require additional information.

\section{Conclusion}
We developed a generalized Langevin description connecting
memory-kernel structure to the sign, shape, and protocol
dependence of the Kovacs response. Building on the
relaxation-spectrum analysis of Prados and Brey~
\cite{Prados2010}, we identify sufficient conditions
directly on the kernel: for the massless harmonic model
with positive instantaneous friction, nonzero, regular and
decaying completely monotone kernels generate a positive
relaxation spectrum and hence a normal hump with a unique
maximum.

A single exponential memory component already produces normal,
anomalous, and damped oscillatory responses within the stable
parameter regime. Its Markovian embedding relates the initial
post-switch direction to the sign of the feedback from the hidden
variable. This gives a simple kernel representation of anomalous
behavior already known to occur within linear
response~\cite{SanchezRey2021}. Comparison with a finite-mass harmonic
oscillator further shows that an anomalous minimum alone does not
identify the underlying memory mechanism. Although the two models
can have identical decay rates, their responses to the imposed
force differ: an ideal force step produces a velocity jump in the
overdamped GLE, whereas the inertial velocity remains continuous.

The protocol dependence provides additional information
about the relaxation spectrum. For positive finite sums
of exponentials with distinct memory times, we showed
that the time between the second switch and the hump
maximum remains unchanged as the intermediate force is
varied throughout the protocol family if and only if the
memory kernel contains a single exponential. This
establishes the converse to the known two-mode
factorization~\cite{Prados2010}.
We also showed that the hump height depends jointly on memory parameters and the driving protocol: increasing the memory strength can suppress the hump at fixed finite forces. This highlights the more general distinction between memory encoded in the underlying dynamics and memory revealed by a particular observable and driving protocol. Interpreting these signatures requires distinguishing observable relaxation times from kernel memory times. In particular, the asymptotic height–waiting-time relation reveals the slowest observable relaxation rate, whereas extracting the underlying kernel memory times requires a model of the kernel together with additional information from the measured response.

The applications in Sec.~\ref{sec:fitting} demonstrate how this
description can be used to extract effective memory parameters
from published literature data. Kernels with two and three exponential components
describe the main features of nanoparticle orientation and
responsive-colloid density relaxation, respectively. In both cases,
the parameters were fitted to a single protocol and then used
without refitting to predict the remaining responses. The agreement
across protocols supports the usefulness of a compact linear
description even for these complex systems. The larger deviations
at low final electric fields in the nanoparticle examples also reveal its limitations, including the affine stationary response and the assumption of fixed
relaxation dynamics. 

The inferred kernel times characterize hidden dynamics within the
chosen reduced description; their assignment to individual
microscopic processes requires further information and deserve future study. 
Other interesting next steps of study may include the separation of nonlinear stationary response
from changes in the memory kernel, using generalized
coarse-graining approaches~\cite{Schilling2022,Netz2024,Hery2024}.
Colloids under piston compression may provide a concrete
setting for testing observable-dependent memory and its
connection to storage and dissipation~
\cite{MonchoJorda2026}. Quantum Kovacs phenomena~\cite{Cugliandolo2004}
raise the complementary question of which signatures can
be captured by effective classical memory and which require
quantum coherence. Combining such comparisons with
independent relaxation measurements would strengthen
the use of Kovacs protocols as probes of hidden dynamics.

\section*{Acknowledgments}
We thank Leïla Moueddene for valuable discussions and a critical reading of the manuscript. A.D. thanks Nils Göth for all practical advice and day-to-day support and for a critical reading of the manuscript. We thank M. Ibáñez, R.A. Rica-Alarcón and M. Jiménez for providing us their experimental data.
J.D. acknowledges funding by the Deutsche Forschungsgemeinschaft (DFG) via the Research Unit FOR 5099 “Reducing complexity of nonequilibrium systems” (Project No. 431945604). We acknowledge support by the Open Access Publication Fund of the University of Freiburg.

\section*{Conflicts of Interest}
The authors declare to have no conflicts of interest.

\section*{AI Use Disclosure}

ChatGPT (OpenAI; GPT-6) was used under
the authors' direction to assist with analytical
derivations and manuscript preparation. It suggested
using Bernstein theory to establish the existence of
a normal Kovacs hump
(Sec.~\ref{sec:general_kernels}), generated proposed
proofs and derivations for the protocol dependence of
the peak delay
(Appendix~\ref{sec:proof_tk_not_constant}) and the
asymptotic scalings
(Appendix~\ref{sec:asymptotes}), and provided a shorter
alternative derivation for
Appendix~\ref{sec:multiexp_solution}, for which the
authors had previously obtained a different derivation.
It also assisted with the formulation and revision of
scientific explanations. The authors reviewed and
independently checked the mathematical arguments,
assumptions, and resulting expressions, revised the
output where necessary, and take full responsibility
for the results and final manuscript.

\bibliography{gle_numerical} 

\appendix

\section{Position and velocity at force steps}
\label{sec:discussion_instant_damping}

The overdamped limit of a GLE requires care when the friction
kernel contains no instantaneous contribution.
\cite{Nascimento2019,Netz2026,DiTerlizzi2020,Klimek2025a}
Here, we consider a regular memory kernel with finite $K(0)$
and a locally integrable derivative.

Without instantaneous friction, the mean equation is
\begin{equation}
    0=-kx(t)-\int_0^t K(t-t')\dot{x}(t')\,dt'+f(t).
\end{equation}
Integration by parts gives
\begin{equation}
    [k+K(0)]x(t)
    =K(t)x(0)
    -\int_0^t K'(t-t')x(t')\,dt'+f(t).
\end{equation}
At a force step at time $t_s>0$, the history terms on the
right-hand side remain continuous, whereas $f$ jumps.
Consequently,
\begin{equation}
    [k+K(0)]\Delta x=\Delta f,
\end{equation}
where $\Delta x=x(t_s^+)-x(t_s^-)$ and
$\Delta f=f(t_s^+)-f(t_s^-)$.
Thus, provided $k+K(0)\neq0$, an ideal force step produces
a position jump. The memory convolution is understood
to include the contribution from this jump.

With instantaneous friction $\gamma>0$, the equation becomes
\begin{equation}
    \gamma\dot{x}(t)
    =-kx(t)-\int_0^t K(t-t')\dot{x}(t')\,dt'+f(t).
\end{equation}
A finite force step now leaves $x$ continuous.
The restoring force and the memory integral are therefore
continuous at the switch, and taking the difference of
the equations immediately before and after it yields
\begin{equation}
    \gamma\Delta\dot{x}=\Delta f.
    \label{eq:velocity_jump}
\end{equation}
Instantaneous friction thus permits a velocity jump while
preserving continuity of the position. For the second
switch of the Kovacs protocol, $\Delta f=f_2$.
The same reasoning applies at the initial switch when
the stationary prehistory is included.
These statements concern ideal force steps and regular
memory kernels; singular kernels require separate analysis.

\section{Positive relaxation spectrum for completely monotone kernels}
\label{sec:bernstein_stuff}

We consider the overdamped GLE with $k>0$, $\gamma>0$,
and a completely monotone memory kernel satisfying the
regularity and decay assumptions of
Sec.~\ref{sec:general_kernels}.
For vanishing initial conditions, its Laplace-domain
response function is
\begin{equation}
    \chi(s)=\frac{1}{k+\gamma s+sK(s)}.
\end{equation}

By the Bernstein representation theorem, complete
monotonicity of $K(t)$ implies that its Laplace transform
$K(s)$ is a Stieltjes function.
Consequently, $sK(s)$ is a complete Bernstein function.
The sum $k+\gamma s+sK(s)$ is therefore also a complete
Bernstein function, and its reciprocal $\chi(s)$ is
a Stieltjes function.\cite{Koumandos2016,Schilling2012}

Since $\chi(s)\to0$ as $s\to\infty$, its Stieltjes
representation has no constant term.
Moreover, $K(t)\to0$ implies $sK(s)\to0$ as $s\to0^+$,
so that $\chi(0)=1/k$ is finite and there is no
zero-rate contribution.
Hence,
\begin{equation}
    \chi(s)=\int_{(0,\infty)}
    \frac{\rho(d\lambda)}{s+\lambda},
\end{equation}
where $\rho$ is a nonnegative measure.
Inverse Laplace transformation gives
\begin{equation}
    \chi(t)=\int_{(0,\infty)}
    e^{-\lambda t}\rho(d\lambda).
\end{equation}
Thus, the response is a positive superposition of
exponential decays. The measure may contain discrete
contributions, as in the finite exponential sums
considered in Sec.~\ref{sec:multiexp}.

The normalized direct relaxation function consequently
also has a positive relaxation spectrum:
\begin{equation}
    \phi_x(t)
    =k\int_t^\infty\chi(u)\,du
    =k\int_{(0,\infty)}
    \frac{e^{-\lambda t}}{\lambda}\rho(d\lambda),
\end{equation}
with $\phi_x(0)=1$.
This establishes the spectral property used in
Sec.~\ref{sec:general_kernels} and
App.~\ref{sec:Prados_relation} to characterize the
normal Kovacs hump.

\section{Normal-hump properties of a positive relaxation spectrum}
\label{sec:Prados_relation}

For completeness, we give a spectral derivation of the
positivity and uniqueness properties established in the
linear-response analysis of Prados and Brey.\cite{Prados2010}
Let
\begin{equation}
    \phi_x(t)=\int_0^\infty
    p(\lambda)e^{-\lambda t}\,d\lambda,
    \qquad p(\lambda)\geq0,
\end{equation}
where the distribution may include discrete contributions,
has no mass at zero, and is not concentrated at a single
rate. Evaluating the spectral representation at \(t=0\) gives \(\int_0^\infty p(\lambda)\,d\lambda=\phi_x(0)=1\). For $t_w>0$, set $\nu=\phi_x(t_w)$ and write
$u=t-t_w$. Equation~\eqref{eq:kovacs_superposition_general}
gives
\begin{align}
    {\cal Q}(u)
    &:=(1-\nu)K^*(t_w+u)\\
    &=\phi_x(t_w+u)-\phi_x(t_w)\phi_x(u)\\
    &=\int_0^\infty p(\lambda)
    \bigl[e^{-\lambda t_w}-\nu\bigr]
    e^{-\lambda u}\,d\lambda.
\end{align}

Positivity follows by inserting the identity \(1=\int_0^\infty p(\mu)\,d\mu\) and symmetrizing:
\begin{align}
    {\cal Q}(u)
    =\frac{1}{2}\int_0^\infty\!\!\int_0^\infty
    &p(\lambda)p(\mu)
    \bigl[e^{-\lambda t_w}-e^{-\mu t_w}\bigr] \nonumber\\
    &\times
    \bigl[e^{-\lambda u}-e^{-\mu u}\bigr]
    \,d\lambda\,d\mu.
\end{align}
For $u>0$, the two factors in square brackets have the
same sign. Since the spectrum contains more than one
rate, ${\cal Q}(u)>0$. Moreover, ${\cal Q}(0)=0$ and
${\cal Q}(u)\to0$ as $u\to\infty$, so the response attains
a maximum at a finite positive delay.

To establish uniqueness, define
\begin{equation}
    \lambda_*=-\frac{\ln\nu}{t_w}.
\end{equation}
The factor $e^{-\lambda t_w}-\nu$ is positive below
$\lambda_*$ and negative above it. At any stationary
point $u_s>0$, ${\cal Q}'(u_s)=0$, and hence
\begin{align}
    {\cal Q}''(u_s)
    &={\cal Q}''(u_s)+\lambda_*{\cal Q}'(u_s)\\
    &=\int_0^\infty
    \lambda(\lambda-\lambda_*)p(\lambda)
    \bigl[e^{-\lambda t_w}-\nu\bigr]
    e^{-\lambda u_s}\,d\lambda\\
    &<0.
\end{align}
The integrand is nonpositive at every rate, and the
inequality is strict because the spectrum is not
concentrated at $\lambda_*$. Every stationary point is
therefore a strict maximum. Two distinct maxima would
require an intervening stationary point that is not a
strict maximum, so the maximum is unique.

If the spectrum is concentrated at a single rate,
$\phi_x(t_w+u)=\phi_x(t_w)\phi_x(u)$ and the Kovacs
response vanishes identically. This exceptional case
is excluded by the nontrivial decaying memory kernels
considered in Sec.~\ref{sec:general_kernels}.

\section{Multiexponential kernels: spectrum and peak timing}

\subsection{Relaxation rates and positive weights}
\label{sec:multiexp_solution}

For $C_i>0$ and distinct positive memory times, define
$r_i= {\tau}_i^{-1}$, ordered as
$0<r_1<\cdots<r_N$.
The dimensionless response function is
\begin{equation}
     {\chi}( {s})
    =\left[
    1+ {s}
    +\sum_{i=1}^{N}\frac{C_i {s}}{ {s}+r_i}
    \right]^{-1}.
\end{equation}
Its poles $ {s}=- {\lambda}$ are determined by
\begin{equation}
    F( {\lambda})
    :=1- {\lambda}
    -\sum_{i=1}^{N}
    \frac{C_i {\lambda}}{r_i- {\lambda}}=0.
\end{equation}
Between its singularities, this function is strictly
decreasing:
\begin{equation}
    F'( {\lambda})
    =-1-\sum_{i=1}^{N}
    \frac{C_i r_i}{(r_i- {\lambda})^2}<0.
\end{equation}
Since $F(0)=1$, and $F$ runs from $+\infty$ to $-\infty$
between successive singularities and on $(r_N,\infty)$,
there is exactly one root in each interval
$(0,r_1),(r_1,r_2),\dots,(r_N,\infty)$.
Consequently,
\begin{equation}
    0< {\lambda}_0<r_1< {\lambda}_1
    <\cdots<r_N< {\lambda}_N.
\end{equation}

The residues at these simple poles give
\begin{align}
     {\chi}( {t})
    &=\Theta( {t})\sum_{j=0}^{N}
     {a}_j e^{- {\lambda}_j {t}},\\
     {a}_j
    &=\left[
    1+\sum_{i=1}^{N}
    \frac{C_i r_i}{(r_i- {\lambda}_j)^2}
    \right]^{-1}>0.
\end{align}
This explicitly realizes the positive spectral
representation established in
App.~\ref{sec:bernstein_stuff} using standard
Stieltjes-function results.\cite{Schilling2012}

For $N=1$, with $ {\tau}= {\tau}_1$, the
coefficients can equivalently be written as
\begin{equation}
    \begin{aligned}
         {a}_0
        &=\frac{1- {\lambda}_0 {\tau}}
        { {\tau}( {\lambda}_1- {\lambda}_0)},\\
         {a}_1
        &=\frac{ {\lambda}_1 {\tau}-1}
        { {\tau}( {\lambda}_1- {\lambda}_0)}.
    \end{aligned}
    \label{eq:monoexp_coeffs}
\end{equation}

\subsection{Protocol dependence of the peak delay}
\label{sec:proof_tk_not_constant}

For a relaxation function containing two exponential
modes, Prados and Brey\cite{Prados2010} established
factorization of the Kovacs hump into a protocol-dependent
amplitude and a fixed shape. The peak delay is therefore
independent of the waiting time and equals
\begin{equation}
     {t}_K
    =\frac{\ln( {\lambda}_1/ {\lambda}_0)}
    { {\lambda}_1- {\lambda}_0}.
\end{equation}
Here, we show that exact protocol independence is
impossible with three or more distinct contributing
rates under the assumptions above.

Hold the kernel and $ {f}_1$ fixed and vary
$ {f}_2>0$, so that $ {t}_w$ spans $(0,\infty)$.
If the peak delay were a constant $T>0$, the matching
and maximum conditions would require
\begin{equation}
    \frac{
    \sum_j( {a}_j/ {\lambda}_j)
    e^{- {\lambda}_j {t}_w}}
    {\sum_j {a}_j/ {\lambda}_j}
    =
    \frac{
    \sum_j {a}_j e^{- {\lambda}_j T}
    e^{- {\lambda}_j {t}_w}}
    {\sum_j {a}_j e^{- {\lambda}_j T}}
\end{equation}
for every $ {t}_w>0$.
Linear independence of the exponentials, together
with nonzero weights, then implies
\begin{equation}
     {\lambda}_j e^{- {\lambda}_j T}=B
    \qquad\text{for every }j,
\end{equation}
where
\begin{equation}
    B=
    \frac{\sum_j {a}_j e^{- {\lambda}_j T}}
    {\sum_j {a}_j/ {\lambda}_j}>0.
\end{equation}
However, the function $\lambda e^{-\lambda T}$
strictly increases for $\lambda<1/T$ and strictly
decreases for $\lambda>1/T$. It can therefore equal
the same positive constant at at most two distinct
positive rates. For $N>1$, the $N+1$ rates found above
contradict this requirement.

Thus, for positive exponential kernel components
with distinct memory times, a protocol-independent
peak delay is possible only for $N=1$.
This excludes exact independence throughout the
protocol family, but permits approximately constant
delays over restricted ranges and constant limiting
values for small and large quenches.

\section{Asymptotic scalings for a monoexponential memory kernel}
\label{sec:asymptotes}
\label{sec:scaling}

\begin{figure*}[tb]
    \centering \includegraphics[width=0.7\linewidth]{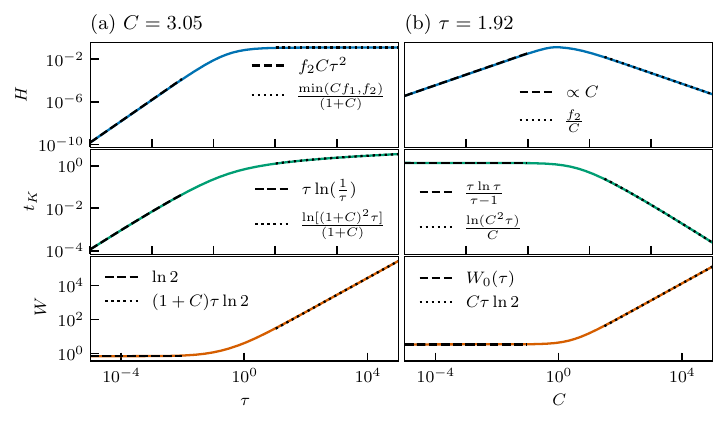}
    \caption{Scalings of the hump characteristics $H, t_K$ and $W$ for a monoexponential memory with memory strength $C$ and fixed memory time $\tau$ for a fixed protocol with $f_1=1, f_2=0.5$ and a vanishing final force. Shown are the asymptotic scalings for (a) fixed $C$ and (b) fixed $\tau$.}
    \label{fig:memory_scalings}
\end{figure*}

We derive the limits in Table~\ref{tab:kovacs_scalings}
and the optimal memory strengths discussed in
Sec.~\ref{sec:significance}. Throughout, $f_1,f_2>0$
are fixed and finite. Unless stated otherwise, the
kernel parameter not taken to a limit is also fixed
and positive.

\subsection{Relations used in the expansions}

The rates in Eq.~\eqref{eq:rates} are
\begin{equation}
    \lambda_{0,1} = \frac{1+ \tau(1+C) \mp \sqrt{(1+ \tau(1+C))^2 - 4\tau}}{2 \tau}
\end{equation}
and satisfy Eq.~\eqref{eq:rates_memory}:
\begin{equation}
    \lambda_0+\lambda_1=1+C+\frac{1}{\tau},
    \qquad
    \lambda_0\lambda_1=\frac{1}{\tau}.
    \label{eq:asym_rate_identities}
\end{equation}
Using these identities in Eq.~\eqref{eq:monoexp_coeffs}
gives
\begin{align}
    \frac{a_0}{\lambda_0}
        &=\frac{\lambda_1-1}{\lambda_1-\lambda_0},
    &
    \frac{a_1}{\lambda_1}
        &=\frac{1-\lambda_0}{\lambda_1-\lambda_0},
        \nonumber\\
    \frac{a_0a_1}{\lambda_0\lambda_1}
        &=\frac{C}{(\lambda_1-\lambda_0)^2}.
    \label{eq:asym_weights}
\end{align}
The matching condition, Eqs.~\eqref{eq:def_Il}
and~\eqref{eq:waiting_time_cond}, becomes
\begin{equation}
    \frac{a_0}{\lambda_0}e^{-\lambda_0t_w}
    +\frac{a_1}{\lambda_1}e^{-\lambda_1t_w}
    =\frac{f_2}{f_1+f_2}.
    \label{eq:asym_matching}
\end{equation}
Using matching to rewrite $I_0(t_w)$, applying
Eq.~\eqref{eq:asym_weights} and Eq.~\eqref{eq:normalization_identities} yields
\begin{align}
    I_0(t_w)&=-I_1(t_w)\nonumber\\
    &=\frac{C(f_1+f_2)}{(\lambda_1-\lambda_0)^2}
    \left(e^{-\lambda_0t_w}-e^{-\lambda_1t_w}\right).
    \label{eq:asym_matched_amplitude}
\end{align}

Maximizing Eq.~\eqref{eq:monoexp_factorized} gives
\begin{align}
    t_K&=\frac{\ln(\lambda_1/\lambda_0)}
                 {\lambda_1-\lambda_0},
    \label{eq:asym_peak_delay}\\
    H&=I_0(t_w)
       \left(1-\frac{\lambda_0}{\lambda_1}\right)
       \left(\frac{\lambda_0}{\lambda_1}\right)^%
       {\lambda_0/(\lambda_1-\lambda_0)}.
    \label{eq:asym_exact_height}
\end{align}
The half-height times satisfy
\begin{align}
    &e^{-\lambda_0(t_i-t_w)}-e^{-\lambda_1(t_i-t_w)}
    \nonumber\\
    &\qquad=\frac12
    \left(e^{-\lambda_0t_K}-e^{-\lambda_1t_K}\right),
    \qquad i=1,2.
    \label{eq:asym_half_height}
\end{align}
When $\lambda_0/\lambda_1\to0$, the maximum of the
difference of exponentials tends to one, so
$H\sim I_0(t_w)$. At the first half-height crossing,
the slow exponential is still close to one; at the
second, the fast exponential is negligible. Thus
\begin{align}
    t_1-t_w&\sim\frac{\ln2}{\lambda_1},
    &t_2-t_w&\sim\frac{\ln2}{\lambda_0},
    \nonumber\\
    W&\sim\frac{\ln2}{\lambda_0}.
    \label{eq:asym_separated_width}
\end{align}

\subsection{Weak memory: $C\to0$}

For fixed $\tau\ne1$, Eq.~\eqref{eq:rates} gives
\begin{equation}
    (\lambda_0,\lambda_1)\longrightarrow
    \begin{cases}
        (1,1/\tau),&\tau<1,\\
        (1/\tau,1),&\tau>1.
    \end{cases}
\end{equation}
Equation~\eqref{eq:asym_weights} shows that the mode
approaching the intrinsic rate $1$ has weight tending
to one, while the other weight vanishes. The matching
condition therefore reduces to
$e^{-t_w}\to f_2/(f_1+f_2)$, giving
\begin{equation}
    t_w\longrightarrow\ln\!\left(\frac{f_1+f_2}{f_2}\right).
    \label{eq:asym_bare_wait}
\end{equation}
Substituting these limits into
Eqs.~\eqref{eq:asym_matched_amplitude}
and~\eqref{eq:monoexp_factorized} yields, to leading
order in $C$,
\begin{align}
    x(t_w+u)\sim{}&
    \frac{C\tau^2(f_1+f_2)}{(\tau-1)^2}
    \nonumber\\
    &\times\left[
        \left(\frac{f_2}{f_1+f_2}\right)^{1/\tau}
        -\frac{f_2}{f_1+f_2}
    \right]
    \nonumber\\
    &\times\left(e^{-u/\tau}-e^{-u}\right).
    \label{eq:asym_small_C_profile}
\end{align}
The two differences have the same sign, so this
expression is positive for both $\tau<1$ and $\tau>1$.
Equation~\eqref{eq:asym_peak_delay} gives
\begin{equation}
    t_K\longrightarrow\frac{\tau\ln\tau}{\tau-1}.
    \label{eq:asym_small_C_delay}
\end{equation}
Evaluating Eq.~\eqref{eq:asym_small_C_profile} at this
delay gives the height, including its prefactor,
\begin{align}
    H\sim{}&
    \frac{C\tau(f_1+f_2)}{\tau-1}\,
    \tau^{-1/(\tau-1)}
    \nonumber\\
    &\times\left[
        \left(\frac{f_2}{f_1+f_2}\right)^{1/\tau}
        -\frac{f_2}{f_1+f_2}
    \right].
    \label{eq:asym_small_C_height}
\end{align}
The prefactor is positive for every fixed $\tau\ne1$,
so $H\propto C$. The amplitude cancels from the
half-height condition. Consequently,
$W\to W_0(\tau)$, the FWHM of
$|e^{-u}-e^{-u/\tau}|$ defined in
Table~\ref{tab:kovacs_scalings}.

At $\tau=1$, the rates instead coalesce:
\begin{equation}
    \lambda_{0,1}=1+\frac{C}{2}
    \mp\sqrt{C+\frac{C^2}{4}}. \label{eq:rates_tau1}
\end{equation}
Both weights tend to $1/2$, and the waiting time
still has the limit in Eq.~\eqref{eq:asym_bare_wait}.
Inserting Eq.~\eqref{eq:rates_tau1} and expanding the two exponential differences in
Eqs.~\eqref{eq:asym_matched_amplitude}
and~\eqref{eq:monoexp_factorized} gives
\begin{align}
    I_0(t_w)&\sim
        \frac{f_2\sqrt C}{2}
        \ln\!\left(\frac{f_1+f_2}{f_2}\right),
        \nonumber\\
    e^{-\lambda_0u}-e^{-\lambda_1u}
        &\sim2\sqrt C\,u e^{-u}.
\end{align}

Hence
\begin{equation}
    x(t_w+u)\sim
    Cf_2\ln\!\left(\frac{f_1+f_2}{f_2}\right)u e^{-u},
\end{equation}
and therefore
\begin{equation}
    H\sim\frac{Cf_2}{e}
       \ln\!\left(\frac{f_1+f_2}{f_2}\right),
    \qquad t_K\to1.
    \label{eq:asym_small_C_tau_one}
\end{equation}
The two half-height crossings of $u e^{-u}$ occur
at $u\approx0.23$ and $u=2.68$, giving
$W\to2.45$. Thus the height is linear in
$C$ also at $\tau=1$. The finite limits of the delay
and width describe the limiting hump shape; at
$C=0$ the hump itself vanishes.

\subsection{Strong memory: $C\to\infty$}

At fixed $\tau$, Eqs.~\eqref{eq:rates}
and~\eqref{eq:asym_weights} give
\begin{align}
    \lambda_0&\sim\frac{1}{C\tau},
    &\lambda_1&\sim C,
    \nonumber\\
    \frac{a_0}{\lambda_0}&\to1,
    &\frac{a_1}{\lambda_1}&\sim\frac{1}{C}.
    \label{eq:asym_large_C_modes}
\end{align}
After the fast waiting-stage transient, the position
is still close to $f_1>0$. Reaching the matching
position therefore requires slow relaxation.
Dropping the fast exponential in
Eq.~\eqref{eq:asym_matching} gives
\begin{align}
    t_w&\sim\frac{1}{\lambda_0}
        \ln\!\left[
            \frac{a_0}{\lambda_0}
            \frac{f_1+f_2}{f_2}
        \right]
        \nonumber\\
       &\sim C\tau\ln\!\left(\frac{f_1+f_2}{f_2}\right).
    \label{eq:asym_large_C_wait}
\end{align}

The post-switch amplitude of the fast mode is nevertheless nonzero:
Eq.~\eqref{eq:def_Il} gives
\begin{equation}
    I_0(t_w)=-I_1(t_w)
    \sim f_2\frac{a_1}{\lambda_1}
    \sim\frac{f_2}{C}.
\end{equation}
Since the rates are widely separated,
Eqs.~\eqref{eq:asym_exact_height},
\eqref{eq:asym_peak_delay},
and~\eqref{eq:asym_separated_width} give
\begin{align}
    H&\sim\frac{f_2}{C},
    &t_K&\sim\frac{\ln(C^2\tau)}{C},
    \nonumber\\
    W&\sim C\tau\ln2.
    \label{eq:asym_large_C_hump}
\end{align}
Thus the height tends to zero at both small and
large $C$. Since it is positive and continuous for
$C>0$, it attains a positive maximum at an
intermediate strength for every fixed $\tau>0$.

\subsection{Short memory: $\tau\to0$}

At fixed $C$, expanding the rates gives

\begin{align}
    \lambda_0&=1-C\tau+O(\tau^2),
    \nonumber\\
    \lambda_1&=\frac{1}{\tau}+C+O(\tau).
\end{align}
Equation~\eqref{eq:asym_weights} then gives
\begin{equation}
    \frac{a_1}{\lambda_1}\sim C\tau^2,
    \qquad
    \frac{a_0}{\lambda_0}\to1.
\end{equation}
the rates are widely separated. Eq.~\eqref{eq:asym_matching} gives that the waiting time again approaches
Eq.~\eqref{eq:asym_bare_wait}. Matching and
Eq.~\eqref{eq:def_Il} imply
$I_0(t_w)=-I_1(t_w)\sim f_2C\tau^2$.
Using the separated-rate results yields
\begin{align}
    H&\sim f_2C\tau^2,
    &t_K&\sim\tau\ln(1/\tau),
    \nonumber\\
    W&\to\ln2.
    \label{eq:asym_small_tau_hump}
\end{align}

The optimal strength is not obtained by keeping
$C$ fixed as $\tau\to0$. To find it, instead hold
$C\tau$ fixed and positive. The same rate and
weight formulas now give
\begin{align}
    \lambda_0&\sim\frac{1}{1+C\tau},
    &\lambda_1&\sim\frac{1+C\tau}{\tau},
    \nonumber\\
    \frac{a_0}{\lambda_0}&\to1,
    &\frac{a_1}{\lambda_1}
        &\sim\frac{C\tau^2}{(1+C\tau)^2}.
\end{align}
Matching requires
$t_w\sim(1+C\tau)\ln[(f_1+f_2)/f_2]$, the fast
waiting-stage exponential is again negligible.
Consequently,
\begin{equation}
    H\sim\frac{f_2C\tau^2}{(1+C\tau)^2}.
    \label{eq:asym_short_memory_height}
\end{equation}
At fixed small $\tau$, the derivative of this
leading expression is
\begin{equation}
    \frac{\partial}{\partial C}
    \frac{f_2C\tau^2}{(1+C\tau)^2}
    =\frac{f_2\tau^2(1-C\tau)}{(1+C\tau)^3}.
\end{equation}
It changes sign at $C\tau=1$, giving
\begin{equation}
    C_{\mathrm{opt}}\sim\frac{1}{\tau},
    \qquad
    H_{\mathrm{opt}}\sim\frac{f_2\tau}{4}.
    \label{eq:asym_short_memory_optimum}
\end{equation}
This attains the global upper bound to leading order as \(\tau\to0\).
Eqs.~\eqref{eq:def_Il}
and~\eqref{eq:asym_exact_height} imply
$H\le I_0(t_w)\le f_2a_1/\lambda_1$.
For $0<\tau<1$, differentiating Eq.~\eqref{eq:asym_weights} gives
\begin{equation}
    \max_{C>0}\frac{a_1}{\lambda_1}
    =\frac{1-\sqrt{1-\tau}}{2}
    \sim\frac{\tau}{4},
\end{equation}
with the weight maximum at $C=1/\tau-1$.
Thus no other choice of $C$ can exceed the leading
height in Eq.~\eqref{eq:asym_short_memory_optimum}.

\subsection{Long memory: $\tau\to\infty$}

At fixed $C>0$, Eqs.~\eqref{eq:rates}
and~\eqref{eq:asym_weights} give
\begin{align}
    \lambda_0&\sim\frac{1}{(1+C)\tau},
    &\lambda_1&\to1+C,
    \nonumber\\
    \frac{a_0}{\lambda_0}&\to\frac{C}{1+C},
    &\frac{a_1}{\lambda_1}&\to\frac{1}{1+C}.
    \label{eq:asym_large_tau_modes}
\end{align}
The rates become widely separated. If the
intermediate force were maintained, the position
between the fast and slow relaxations would approach
\begin{equation}
    x(t)\longrightarrow\frac{Cf_1-f_2}{1+C},
    \qquad
    \lambda_1t\gg1,\quad\lambda_0t\ll1.
\end{equation}
The sign of this plateau determines which part of
the relaxation, the fast or the slow part, reaches $x=0$.

For $Cf_1<f_2$, matching occurs during fast
relaxation. Setting $e^{-\lambda_0t_w}\to1$ in
Eq.~\eqref{eq:asym_matching} gives
\begin{align}
    e^{-\lambda_1t_w}
        &\longrightarrow\frac{f_2-Cf_1}{f_1+f_2},
        \nonumber\\
    t_w&\longrightarrow\frac{1}{1+C}
        \ln\!\left(\frac{f_1+f_2}{f_2-Cf_1}\right).
\end{align}
Equation~\eqref{eq:def_Il} then gives
\begin{equation}
    H\sim I_0(t_w)\longrightarrow\frac{Cf_1}{1+C}.
\end{equation}

For $Cf_1>f_2$, reaching $x=0$ requires slow
relaxation. The fast waiting-stage exponential
vanishes, and Eq.~\eqref{eq:asym_matching} gives
\begin{align}
    e^{-\lambda_0t_w}
        &\longrightarrow\frac{(1+C)f_2}{C(f_1+f_2)},
        \nonumber\\
    t_w&\sim(1+C)\tau
        \ln\!\left[\frac{C(f_1+f_2)}{(1+C)f_2}\right].
\end{align}
Hence
\begin{equation}
    H\sim-I_1(t_w)\longrightarrow\frac{f_2}{1+C}.
\end{equation}
At $Cf_1=f_2$, matching requires $t_w\to\infty$
but $t_w/\tau\to0$: the fast exponential tends to
zero while the slow one tends to one. Both height
expressions then have the same limit. Altogether,
\begin{equation}
    \lim_{\tau\to\infty}H
    =\frac{\min(Cf_1,f_2)}{1+C}.
    \label{eq:asym_long_memory_height}
\end{equation}
The first branch increases with $C$ and the second
decreases, so the long-memory optimum is
\begin{equation}
    C_{\mathrm{opt}}\longrightarrow\frac{f_2}{f_1},
    \qquad
    H_{\mathrm{opt}}\longrightarrow
        \frac{f_1f_2}{f_1+f_2}.
    \label{eq:asym_long_memory_optimum}
\end{equation}
Finally, Eqs.~\eqref{eq:asym_peak_delay}
and~\eqref{eq:asym_separated_width} give, for either
matching regime,
\begin{equation}
    t_K\sim\frac{\ln[(1+C)^2\tau]}{1+C},
    \qquad
    W\sim(1+C)\tau\ln2.
    \label{eq:asym_large_tau_shape}
\end{equation}

\end{document}